\documentclass[a4paper,11pt]{article}
\pdfoutput=1 

\usepackage{jheppub}
\usepackage{tikz}
\usepackage{mathrsfs}
\usepackage{pgfplots}
\usepackage{comment}
\pgfplotsset{compat=1.17}
\usetikzlibrary{patterns}
\usetikzlibrary{decorations.pathmorphing}
\usetikzlibrary{shadows.blur}
\usetikzlibrary{intersections}
\usepackage[T1]{fontenc} 
\usepackage{braket}
\def\Tr{\mathrm{Tr}}
\def\tr{\mathrm{tr}}

\def\be{\begin{equation}}
\def\ee{\end{equation}}

\usepackage{xcolor}
\newcommand{\R}{\mathbb{R}}

\renewcommand{\d}{\mathrm{d}}
\renewcommand{\i}{\mathrm{i}}

\renewcommand{\P}{\mathbb{P}}

\newcommand{\Ai}{\text{Ai}}
\newcommand{\GUE}{\text{GUE}}

\newcommand{\T}{\mathcal{T}}

\usepackage{amsthm}

\theoremstyle{definition}

\theoremstyle{remark}

\title{2D Gravity from Mellin Averaging}

\author{Jonah Kudler-Flam$^{1}$ and}
\author{Badis Labbedi$^{2}$}

\affiliation[1]{School of Natural Sciences, Institute for Advanced Study, Princeton, NJ, USA}
\affiliation[2]{Leinweber Institute for Theoretical Physics, University of Chicago, Chicago, IL, USA}

\emailAdd{jkudlerflam@ias.edu}
\emailAdd{badis@uchicago.edu}

\abstract{Some theories of two-dimensional quantum gravity are understood to be dual to matrix integrals, where an ensemble average over theories is explicit, unlike higher-dimensional theories of quantum gravity where there is no manifest ensemble.
For topological gravity, we show that no ensemble is needed, only a suitable notion of pseudorandomness. Mellin averaging over the rank, $L$, of either a single infinite matrix or an explicitly deterministic family of matrices reproduces the genus expansion to all orders with $\log L$ playing the role of $e^{S_0}$. At late times, the same procedure applied to a single matrix, and to a dense deterministic family, also reproduces the ramp-to-plateau crossover. Mellin averages of connected correlators between matrices of different rank add to the double trumpet a factor that decays exponentially with the length of the wormhole throat, suggestive of a rank-changing domain wall.
}

\begin{document} 
\maketitle
\flushbottom
\def\A{{\mathcal A}}
\def\var{{\mathrm {var}}}
\def\OO{{\mathbb{O}}}

\section{Introduction}\label{sec:1}

In a landmark paper, Saad, Shenker, and Stanford (SSS) demonstrated that Jackiw-Teitelboim (JT) gravity is holographically dual to a double-scaled matrix integral with the agreement of partition functions to all orders in the bulk genus expansion \cite{saad2019jtgravitymatrixintegral}. A critical distinction between this correspondence and conventional examples of holographic duality from AdS/CFT \cite{Maldacena:1997re} is that the single bulk gravitational theory is identified with an ensemble of boundary Hamiltonians, instead of a single fixed theory. This gave a natural interpretation of connected multiboundary geometries, ``wormholes,'' as connected moments of the matrix ensemble, in line with the older idea that wormholes lead to an average over coupling constants \cite{Coleman:1988cy,Giddings:1988cx}.

The detailed understanding of wormholes in JT gravity revived the so-called factorization problem \cite{Maldacena:2004rf}, which concerns how to interpret wormholes in quantum gravity when the dual theory is supposed to be fixed and there are no apparent coupling parameters to average over. Schlenker and Witten put forward the idea that wormholes in the gravitational path integral may be explainable from a more careful examination of the semiclassical (large $N$) limit of holographic conformal field theories via some sort of averaging over $N$ \cite{Schlenker:2022dyo}. Indeed, some observables depend erratically on $N$ and so do not have smooth large $N$ limits themselves. This idea has recently been developed from several perspectives \cite{Liu:2025cml, Kudler-Flam:2025cki, Liu:2025ikq, Kudler-Flam:2026nzz,Wu:2026zop,Perlmutter:2026trb, Liu:2026fnd,Hirano:2026vcu,Bahiru:2026gjd}.

In \cite{Kudler-Flam:2026nzz}, it was proposed that the asymptotic series in $G_{\textrm{N}}$ that the gravitational path integral provides for an observable may be captured by the smooth part of the observable, as extracted by the Mellin transform. That is, consider an observable as a function of $N$, $F(N)$, and take the Mellin transform
\begin{align}
    M_F(s) \equiv \int_1^\infty \d N ~N^{s-1}F(N).
\end{align}
If $F(N)$ grows at most polynomially, the integral converges for sufficiently negative $\Re s$. We assume that its analytic continuation has only simple poles at integer values of $s$. Their residues define the ``Mellin average'' which is the asymptotic series
\begin{align}
    \braket{F(N)}_M = -\sum_{k} \frac{\textrm{Res}_{s= k}(M_F)}{N^k},
\end{align}
with the sum running over the poles.
Under strong assumptions on the behavior of observables in holographic conformal field theories, it was then argued that Mellin averaging is sufficient for capturing wormhole physics in the AdS/CFT correspondence.

If this is really the resolution to the factorization problem in AdS/CFT, one naturally wonders why low and high dimensional models of holography should be treated differently and if there is a way to unify the approaches. We thus ask whether low dimensional models of quantum gravity can have the interpretation of Mellin averaging a fixed family of deterministic theories only dependent on a parameter that characterizes the number of degrees of freedom $N$. 

\begin{figure}
    \centering
    \begin{tikzpicture}[scale=0.85]
 \fill[violet!7] (0,0) rectangle (3,-3);
 \fill[yellow!10] (0,0) rectangle (1.8,-1.8);
 \draw[thick] (0,0) rectangle (3,-3);
 \draw[thick] (0,0) rectangle (1.8,-1.8);
 \draw[thick] (4.4,0) -- (0,0) -- (0,-4.4);
 \draw[thick,dotted] (4.4,0) -- (5.1,0);
 \draw[thick,dotted] (0,-4.4) -- (0,-5.1);
 \node at (4.1,-4.1) {$\ddots$};
 \node at (0.9,-0.9) {$G_{L-k}$};
 \node at (2.4,-2.4) {$G_L$};
 \node at (4.3,-1.5) {$G_\infty$};
 \draw[<->] (0,0.3) -- (1.8,0.3) node[midway,above] {$L-k$};
 \draw[<->] (0,0.95) -- (3,0.95) node[midway,above] {$L$};
\end{tikzpicture}
    \caption{Nested corners of an infinite matrix that define a sequence of Hamiltonians \eqref{eq:HL}.}
    \label{fig:nested}
\end{figure}
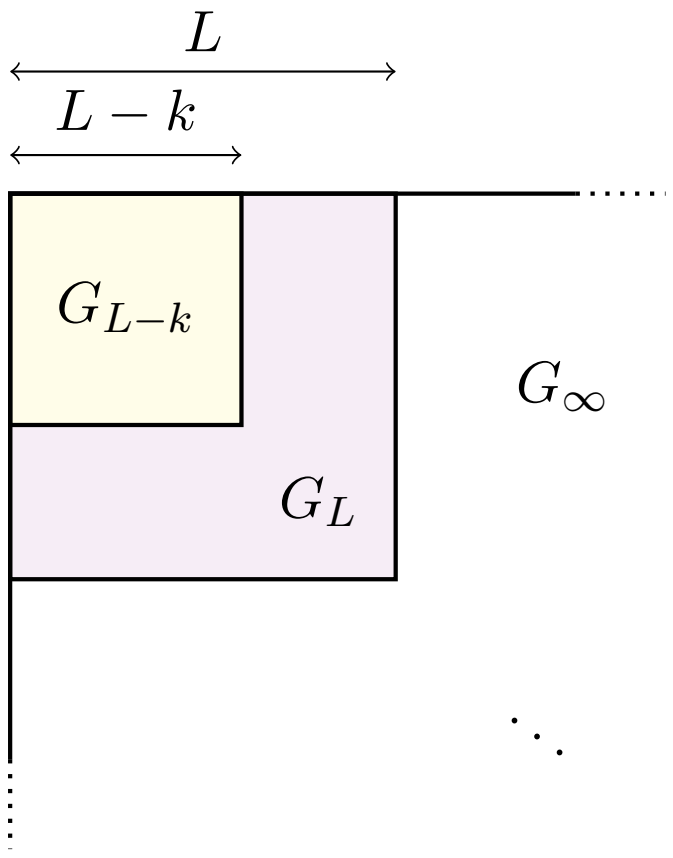

We achieve this in the simple model of topological gravity, which has traditionally been understood as a double-scaled matrix integral \cite{WittenIntersection, Kontsevich:1992,Dijkgraaf:2018vnm}. In particular, we first (Section \ref{sec:singledraw}) take a single draw of an infinite Gaussian Unitary Ensemble (GUE) matrix. Centering and rescaling the spectral edge of each upper-left $L\times L$ corner defines a Hamiltonian $H_L$ (see figure \ref{fig:nested}). These Hamiltonians are correlated with each other because they share many of the same matrix elements. Because each Hamiltonian is fixed, their partition functions trivially factorize, modeling the Hamiltonians of holographic conformal field theories in conventional models of AdS/CFT. Thus, taking a Hamiltonian at any fixed finite $L$ is not dual to a gravitational theory with connected wormholes. 
Nevertheless, we demonstrate for a typical Gaussian draw that Mellin averaging the partition functions with respect to $u = \log L = e^{S_0}$, followed by the connected subtraction, reproduces topological gravity to all orders in the genus expansion. The agreement at all orders is the same level at which the original double-scaled matrix integral agreed with topological gravity. The distinction is that we have replaced the explicit averaging over Hamiltonians by taking the smooth piece of the partition functions in the large $L$ limit using the Mellin averaging procedure.

The single draw reproducing topological gravity still has remnants of the ensemble because our statements are about typical elements of the ensemble. We remove this in Section \ref{sec:determ} by constructing a fully deterministic example of a family of Hamiltonians, labeled by $L$. Our main example is an infinite dimensional tridiagonal matrix whose entries are sums of cosines with frequencies set by primes, of which we consider the nested corners. We also give a second, dense construction, where the matrices under consideration are not corners of any single matrix. In both examples, the properties of the primes make the oscillating phases behave like independent random angles, which enables us to show that for these deterministic families, the Mellin average agrees with topological gravity to all orders in the genus expansion.

This provides an explicit case where Mellin averaging of a fixed dual theory can be understood to give the answer arising from the gravitational path integral, hence satisfying the strong assumptions of \cite{Kudler-Flam:2026nzz} in a controlled setting. We present these examples as merely a proof of principle. We expect there are many other deterministic matrices that will give the same matching to the gravitational path integral. 
The smooth parts of the partition functions of these matrices only differ by terms smaller than any power of $e^{-S_0}$, so the differences are invisible to the gravitational path integral.

A particularly interesting two-boundary observable is the spectral form factor, which is the absolute value squared of the analytically continued partition function $\beta \rightarrow \beta+ \i T$. At late times, this captures the chaotic energy level statistics of the quantum theory, first with a linear in $T$ ramp and then, at times of order $e^{S_0}$, a plateau. For any fixed theory, these are highly erratic functions in time with the fluctuations in time as large as the signal. However, in gravity, only a smooth function in time is reproduced. For the ramp, this is the two-boundary ``double cone'' wormhole \cite{Saad:2018bqo} which is a universal construction in any dimension.

The focus of \cite{Kudler-Flam:2026nzz} was investigating whether the double cone could be explained via Mellin averaging. In order to probe how erratically the spectral form factor behaves as a function of $N$ in, say, $\mathcal{N} = 4$ super Yang-Mills with gauge group $SU(N)$, it is informative to set up asymptotic boundary conditions with $Z_N(\i T)$ and $Z_{N+\delta N}(-\i T)$ where $\delta N$ is some integer much less than $N$. For these boundary conditions, the double cone saddle still exists, but has $\delta N$ D3-branes in the interior. The exponential decay rate, with $\delta N$, of the on-shell action was interpreted as the oscillation rate of the spectral form factor, in $N$. 

In the simple model of Section \ref{sec:singledraw}, there is a natural analog of these boundary conditions, which are the connected two-point function, under Mellin averaging, of the partition functions for the theory with Hamiltonian $H_L$ and the one with $H_{L-k}$, the analog of changing $N$. This class of observables is not part of the ordinary definition of topological gravity. However, we are able to compute it from the matrix theory directly in Section \ref{sec:defect}. The result is a double trumpet amplitude weighted by $e^{-\mu \ell}$, where $\ell$ is the length of the throat and $\mu \propto k/(L^{2/3}e^{S_0/3})$, which suggests the interpretation of a defect sourced by a massive particle. This rank-changing defect is the analog of the D-brane in the higher dimensional examples.

The plateau in the spectral form factor remains significantly more challenging to see from gravity in general. In two dimensions, there has been significant progress by going to the so-called $\tau$-scaling limit in the canonical ensemble \cite{Blommaert:2022lbh,Saad:2022kfe}. In this limit, the genus expansion is convergent and the crossover from the linear ramp to constant plateau can be explicitly computed. See \cite{Blommaert:2023vbz, Liu:2026fnd} for progress towards the plateau from the higher dimensional gravitational path integral. We show in Section \ref{sec:plateau} that this limit is also amenable to Mellin averaging, so the plateau is visible from a single draw of the infinite GUE matrix and from the dense deterministic construction. We have not shown it to hold for the tridiagonal construction.

\section{Topological Gravity}\label{sec:topgrav}

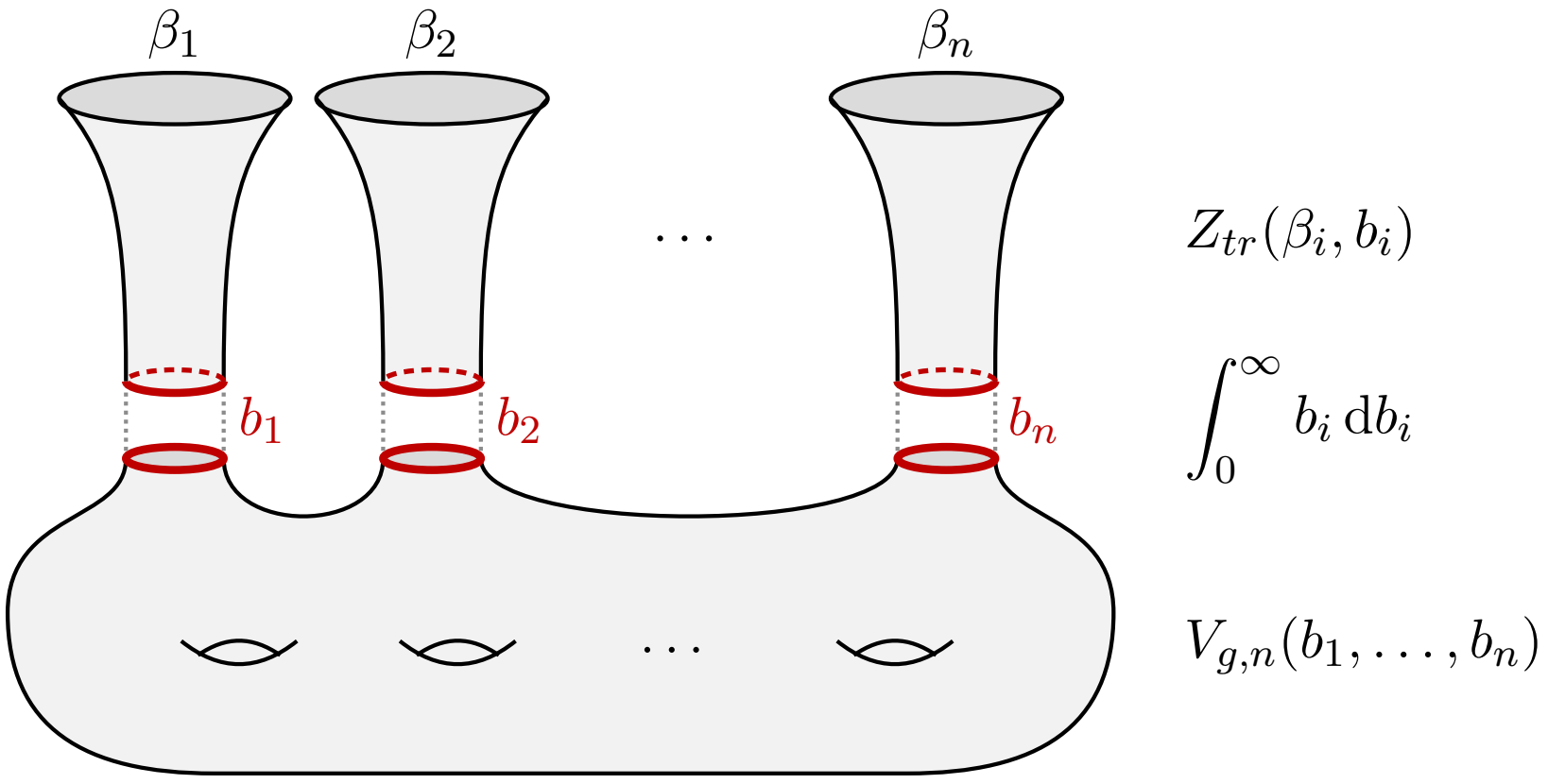
\begin{figure}
    \centering
    \begin{tikzpicture}[scale=0.9,
    surf/.style={fill=black!5},
    hole/.style={fill=black!14},
    geo/.style={line width=1.6pt,red!75!black},
    geoback/.style={line width=1.0pt,red!75!black,dash pattern=on 2pt off 1.5pt},
    glue/.style={thick,black!45,densely dotted}]
 \def\nw{0.38}  
 \def\nh{0.09}  
 \def\aw{0.9}   
 \def\ah{0.2}   
 \def\yt{0.6}   
 \def\ya{2.8}   
 \fill[surf] (-3-\nw,0)
   .. controls (-3-\nw,-0.5) and (-4.3,-0.4) .. (-4.3,-1.2)
   .. controls (-4.3,-2.1) and (-3.7,-2.45) .. (-2.7,-2.45) -- (2.7,-2.45)
   .. controls (3.7,-2.45) and (4.3,-2.1) .. (4.3,-1.2)
   .. controls (4.3,-0.4) and (3+\nw,-0.5) .. (3+\nw,0)
   arc[start angle=0,end angle=180,x radius=\nw,y radius=\nh]
   .. controls (3-\nw,-0.6) and (-1+\nw,-0.6) .. (-1+\nw,0)
   arc[start angle=0,end angle=180,x radius=\nw,y radius=\nh]
   .. controls (-1-\nw,-0.6) and (-3+\nw,-0.6) .. (-3+\nw,0)
   arc[start angle=0,end angle=180,x radius=\nw,y radius=\nh] -- cycle;
 \draw[thick] (-3-\nw,0)
   .. controls (-3-\nw,-0.5) and (-4.3,-0.4) .. (-4.3,-1.2)
   .. controls (-4.3,-2.1) and (-3.7,-2.45) .. (-2.7,-2.45) -- (2.7,-2.45)
   .. controls (3.7,-2.45) and (4.3,-2.1) .. (4.3,-1.2)
   .. controls (4.3,-0.4) and (3+\nw,-0.5) .. (3+\nw,0);
 \draw[thick] (3-\nw,0) .. controls (3-\nw,-0.6) and (-1+\nw,-0.6) .. (-1+\nw,0);
 \draw[thick] (-1-\nw,0) .. controls (-1-\nw,-0.6) and (-3+\nw,-0.6) .. (-3+\nw,0);
 \foreach \hx in {-2.5,-0.8,2.6} {
   \draw[thick] (\hx-0.45,-1.42) .. controls (\hx-0.15,-1.66) and (\hx+0.15,-1.66) .. (\hx+0.45,-1.42);
   \draw[thick] (\hx-0.32,-1.53) .. controls (\hx-0.1,-1.38) and (\hx+0.1,-1.38) .. (\hx+0.32,-1.53);
 }
 \node at (0.9,-1.5) {$\cdots$};
 \foreach \xc/\lab in {-3/1,-1/2,3/n} {
   \fill[hole] (\xc,0) ellipse[x radius=\nw,y radius=\nh];
   \draw[geo] (\xc,0) ellipse[x radius=\nw,y radius=\nh];
   \fill[surf] (\xc-\nw,\yt)
     .. controls (\xc-\nw,\yt+1.2) and (\xc-\nw-0.08,\ya-0.5) .. (\xc-\aw,\ya)
     arc[start angle=180,end angle=0,x radius=\aw,y radius=\ah]
     .. controls (\xc+\nw+0.08,\ya-0.5) and (\xc+\nw,\yt+1.2) .. (\xc+\nw,\yt)
     arc[start angle=0,end angle=-180,x radius=\nw,y radius=\nh] -- cycle;
   \fill[hole] (\xc,\ya) ellipse[x radius=\aw,y radius=\ah];
   \draw[thick] (\xc-\nw,\yt) .. controls (\xc-\nw,\yt+1.2) and (\xc-\nw-0.08,\ya-0.5) .. (\xc-\aw,\ya);
   \draw[thick] (\xc+\nw,\yt) .. controls (\xc+\nw,\yt+1.2) and (\xc+\nw+0.08,\ya-0.5) .. (\xc+\aw,\ya);
   \draw[thick] (\xc,\ya) ellipse[x radius=\aw,y radius=\ah];
   \draw[geo] (\xc+\nw,\yt) arc[start angle=0,end angle=-180,x radius=\nw,y radius=\nh];
   \draw[geoback] (\xc+\nw,\yt) arc[start angle=0,end angle=180,x radius=\nw,y radius=\nh];
   \draw[glue] (\xc-\nw,0.06) -- (\xc-\nw,\yt-0.06);
   \draw[glue] (\xc+\nw,0.06) -- (\xc+\nw,\yt-0.06);
   \node at (\xc,\ya+0.5) {$\beta_{\lab}$};
   \node[red!75!black] at (\xc+\nw+0.3,0.3) {$b_{\lab}$};
 }
 \node at (1,1.7) {$\cdots$};
 \node[anchor=west] at (4.7,1.75) {$Z_{tr}(\beta_i,b_i)$};
 \node[anchor=west] at (4.7,0.3) {$\displaystyle\int_0^\infty b_i\,\mathrm{d}b_i$};
 \node[anchor=west] at (4.7,-1.45) {$V_{g,n}(b_1,\dots,b_n)$};
\end{tikzpicture}
    \caption{The decomposition of connected $n$-boundary contributions to the gravitational path integral.}
    \label{fig:pathintegral}
\end{figure}

We begin with a short review of topological gravity from a modern perspective by considering it as the low temperature limit of JT gravity. This can be seen from both sides of the duality. JT gravity is a two dimensional gravity theory of a dilaton $\phi$ and metric $g_{\mu\nu}$ and we consider negative cosmological constant. The observables in the theory are set by asymptotic boundary conditions on $n$ boundaries with regulated lengths $\beta_1/\epsilon,\dots, \beta_n/\epsilon$ and $\phi =\gamma/\epsilon$ on all boundaries. $\gamma$ sets the units of energy and is conventionally taken to be $1/2$. The gravitational path integral with these boundary conditions can be usefully organized into $n$ ``trumpets'' connecting the asymptotic regions to finite geodesic boundaries in the bulk of lengths $b_1,\dots ,b_n$ and the core hyperbolic manifold with $n$ geodesic boundaries and genus $g$ (see figure \ref{fig:pathintegral}). The path integral over all such geometries is then expressed as the volumes of the moduli space of Riemann surfaces \cite{saad2019jtgravitymatrixintegral}
\begin{align}
    Z_{g,n}(\beta_1,\dots,\beta_n) = e^{-S_0(2g+n-2)}\int_{\R_+^n}\prod_{i=1}^n\big[b_i\,\d b_i\,Z_{\tr}(\beta_i,b_i)\big]V_{g,n}(b_1,\dots,b_n)
\end{align}
where $V_{g,n}(b_1,\dots,b_n)$ is the Weil-Petersson volume of the moduli space of hyperbolic Riemann surfaces with genus $g$ and $n$ geodesic boundaries of lengths $b_1,\dots,b_n$ and
$Z_{\tr}(\beta,b)=(4\pi\beta)^{-1/2} {e^{-{b^2}/{4\beta}}}$ is the trumpet path integral.

We consider taking the low temperature limit of these gravity amplitudes which means that we scale each $\beta$ by some large constant $\Lambda$. The trumpet factor
\begin{align}
    Z_{\tr}(\Lambda \beta,b) = (4\pi \Lambda \beta )^{-1/2}e^{-b^2/(4\Lambda \beta)}
\end{align}
cuts off each $b$ integral at $b \sim\sqrt{\Lambda \beta}$, so every $b$ integral is dominated by geodesic lengths of order $\sqrt{\Lambda}$. 

In this limit, the Weil-Petersson volumes simplify. This can be seen because they are expressed as the following integrals over the compactified moduli space
\cite{Mirzakhani:2006eta}
\begin{align}
\begin{aligned}
     V_{g,n}(b_1,\dots,b_n) &= \int_{\overline{\mathcal{M}}_{g,n}}\exp\left( 2\pi^2 \kappa_1 + \frac{1}{2}\sum_{i = 1}^n b_i^2 \psi_i\right) 
     \\ &= \frac{1}{(3g-3+n)!}\int_{\overline{\mathcal{M}}_{g,n}}\left( 2\pi^2 \kappa_1 + \frac{1}{2}\sum_{i = 1}^n b_i^2 \psi_i\right)^{3g-3+n}
\end{aligned}
\end{align}
where $2\pi^2 \kappa_1$ is the Weil-Petersson symplectic form \cite{Wolpert:1983} and $\psi_i$ is the first Chern class of the cotangent line bundle at the $i^{th}$ boundary. In the low temperature limit, the $2\pi^2 \kappa_1$ term drops out and the remaining term is the intersection number volume that appears in topological gravity. In total, after rescaling $b_i\to\sqrt{\Lambda}b_i$
\begin{align}
    Z_{g,n}(\Lambda\beta_1,\dots,\Lambda\beta_n) \simeq e^{-\tilde{S}_0(2g+n-2)}\int_{\R_+^n}\prod_{i=1}^n\big[b_i\,\d b_i\,Z_{\tr}(\beta_i,b_i)\big]\tilde{V}_{g,n}(b_1,\dots,b_n),
\end{align}
where $\tilde{S}_0 = S_0 - \tfrac{3}{2}\log \Lambda$ and $\tilde{V}$ is the intersection number volume defined by stripping off the large $\Lambda$ power
\begin{align}
    \tilde{V}_{g,n}(b_1,\dots,b_n)= \frac{1}{(3g-3+n)!}\int_{\overline{\mathcal{M}}_{g,n}}\left( \frac{1}{2}\sum_{i = 1}^n b_i^2 \psi_i\right)^{3g-3+n}
\end{align}
Taking $\Lambda \rightarrow \infty$ with $\Lambda e^{-2S_0/3}$ held fixed, all topologies contribute to the partition functions. From now on, we will write $S_0$ for the effective topological coupling $\tilde S_0$.

On the matrix side of the duality, the same limit is described by the soft edge of a Hermitian matrix ensemble. The double-scaled matrix integral dual to JT gravity has a leading spectral density proportional to $\sinh(2\pi \sqrt{E})$. The leading term in the low temperature expansion is proportional to $\sqrt{E}$, so the topological gravity limit retains only a square-root edge. Such an edge is universal in Hermitian random matrix ensembles, and the Gaussian Unitary Ensemble (GUE), with its semicircle distribution, gives a particularly simple realization. The details of the potential away from the edge disappear in the low temperature limit and only the Airy model remains, which is the conventional matrix dual to topological gravity \cite{saad2019jtgravitymatrixintegral,WittenIntersection,Kontsevich:1992}.

In our normalization we will take $L\times L$ GUE matrices with measure proportional to $e^{-\Tr H^2/2}\,\d H$, which is equivalently defined by taking the diagonal elements to be independent real Gaussian variables and the off diagonal complex Gaussian variables, with unit variance. With this normalization, the upper edge of the semicircle spectrum is at $2\sqrt{L}$. The eigenvalues near this endpoint fluctuate on the scale of order $L^{-1/6}$. In terms of $x=L^{1/6}(\lambda -2\sqrt{L})$, the limiting $n$-point correlation functions are the determinants $\det  K_\Ai(x_i, x_j)$ of
the Airy kernel \cite{Forrester:1993vtx,Tracy:1992rf}
\begin{equation}
    K_\Ai(x,y)=\int_0^\infty \d t\ \Ai(x+t)\Ai(y+t).
\end{equation}

We will be considering partition functions of the Airy model, using the low temperature scaling
\begin{equation}
    Z_\Ai(\beta;u)=\sum_j e^{-{\beta}(2/u)^{2/3}\xi_j}, \quad \xi\equiv-x, \quad u = e^{S_{0}},
\end{equation}
where the sum runs over the eigenvalues $\xi_j$ of the Airy model.
The Airy kernel gives the full one-boundary average
\begin{equation}\label{eq:AiryDisk}
    \left\langle Z_\Ai(\beta;u)\right\rangle_{\Ai}= \frac{u}{4\sqrt{\pi}\beta^{3/2}}\exp \left(\frac{\beta^3}{3u^2}\right).
\end{equation}
At leading order in $u$, this gives the disk amplitude of topological gravity, $\tfrac{u}{4\sqrt{\pi}\beta^{3/2}}$. Higher orders in the large $u$ expansion give the amplitudes of adding handles to the disk. 
Similarly, the leading connected two-boundary contribution is the double trumpet obtained by gluing two trumpet boundaries
\begin{align}\label{eq:doubletrumpet}
    Z_{0,2}(\beta_1,\beta_2) = \frac{\sqrt{\beta_1\beta_2}}{2\pi(\beta_1 + \beta_2)},
\end{align}
up to corrections of order $u^{-2}$.
More generally, the connected Airy moments reproduce the intersection-number amplitudes of topological gravity, at every fixed genus and number of boundaries. This is the Witten-Kontsevich correspondence, written in terms of partition functions \cite{WittenIntersection, Kontsevich:1992, Okounkov:2001usa}.

Ordinarily, these observables are obtained by averaging over matrices. For a set $B$ of thermal boundaries, write the Airy moments as
\begin{equation}\label{eq:mB}
    m_B(u)=\left\langle \prod_{a\in B}Z_\Ai(\beta_a;u)\right\rangle_{\Ai}.
\end{equation}
The connected contributions are obtained by the usual subtraction of products of lower moments and their expansion is organized by the Euler characteristic, with a connected surface of genus $g$ and $n$ boundaries carrying the factor $u^{2-2g-n}$.

Suppose instead that for each integer $L$ we define a Hamiltonian $H_L$, with partition function $Z_L(\beta)=\Tr e^{-\beta H_L}$. We allow for $e^{S_0}$ to vary slowly with rank, and in the constructions below we choose $u_L=\log L=e^{S_0}$. For the GUE corners of Section \ref{sec:singledraw}, $u$ enters only through the temperature, which is rescaled by $(2/u)^{2/3}$ in the usual Airy scaling. The density of eigenvalues of $H_L$ near the edge is of order $e^{S_0}\sqrt{E}$, so the partition function at fixed $\beta$ in this scaling is only sensitive to roughly the $e^{S_0}=u_L$ eigenvalues nearest to the spectral edge.

At finite $L$, the GUE averages of these partition functions differ from the Airy model values only by a power of $u$ times $L^{-2/3}$, which is smaller than every power of $1/u$.
Contrary to the more intuitive identification $L = e^{S_0}$, for nested corners, it is necessary for the rank to grow faster than any power of $e^{S_0}$. This is less unusual than it sounds because still only roughly $e^{S_0}$ eigenvalues are important for finite temperature partition functions. The reason the large rank is needed is that the edges of nested GUE corners decorrelate only after a rank change of $k\sim L^{2/3}$ \cite{Forrester:2011}, which is a change of $\sim e^{-u/3}$ in $u$. A rank window can then contain many independent edges while $u$ changes by less than every power of $1/u$. We want the smooth part of the product $F_{B,L}=\prod_{a\in B}Z_L(\beta_a)$ at large $u$ to be $m_B(u)$, even though the value at each particular rank need not resemble an average.

Following \cite{Kudler-Flam:2026dong}, the Mellin transform of the sequence weights each rank by the spacing $u_{L+1}-u_L$
\begin{align}\label{eq:MFB(s)}
    M_{F_B}(s) = \sum_{L> 1}(u_{L+1}-u_L) u_L^{s-1}F_{B,L},
\end{align}
which is the discrete version of $M_{F}(s)=\int_1^\infty \d u\ u^{s-1}F(u)$.
If, for every fixed collection of boundaries and inverse temperatures, the difference
\begin{equation}
    M_{F_B}(s)-M_{m_B}(s)
\end{equation}
extends to an entire function of $s$, then the two Mellin transforms have exactly the same poles and residues. This is because a term $c_k u^{-k}$ in the large-$u$ expansion contributes a pole at $s = k$,
\begin{align}
    \int_1^\infty \d u\, u^{s-1}c_k u^{-k} = \frac{c_k}{k-s},
\end{align}
while terms decaying faster than every power of $u$ only give entire functions.

All coefficients of the Airy asymptotic expansion, and therefore all connected topological gravity amplitudes, follow from the residues of the fixed sequence. By the result of \cite{Kudler-Flam:2026dong}, the same conclusion follows if averaging the $F_{B,L}$ over sufficiently narrow rank windows agrees with $m_B(u)$ to every order in $1/u$. A window is sufficiently narrow if its width $w$ is smaller than every power of $1/u$. This is because averaging $u^{s-1}$ over such a window only changes it by a relative amount of order $|s|w/u$, which is smaller than every power of $1/u$, so the Mellin transforms of the sequence and of its window average differ by an entire function of $s$. This is what we establish in the constructions below.

The moments $m_B(u)$ include contributions from disconnected geometries, which are removed by the usual connected subtraction.
Because a connected surface with genus $g$ and $n$ boundaries carries a factor $e^{-S_0(2g+n-2)} = u^{2-2g-n}$, its contribution appears as a pole at $s=2g+n-2$. Thus the disk gives a pole at $s=-1$, the cylinder the pole at $s=0$, and each additional handle moves the position of poles by 2.

There is clearly no unique microscopic construction with these properties. Once a family has the correct Mellin residues, sufficiently small changes to the Hamiltonians, or more generally changes that alter the Mellin transform of every product of its partition functions by an entire function, leave every perturbative gravitational amplitude unchanged. In particular, in a family with polynomially bounded partition functions, shifts $H_L\mapsto H_L+O(L^{-c})\textbf{1}$ with $c>0$ already produce infinitely many distinct sequences with the same residues, since $L^{-c}$ is exponentially small in $u_L$.

\section{Gravity from a single draw}\label{sec:singledraw}

We now take a single infinite Hermitian Gaussian matrix $G_\infty$ drawn from the unnormalized GUE ensemble. Each off-diagonal entry in the ensemble is an independent unit complex Gaussian while the diagonal entries are real unit Gaussians.
Let $G_L$ be the upper-left $L\times L$ corner of $G_\infty$. Once a single $G_\infty$ is fixed, the entire sequence $G_1,G_2,...$ is determined and no further matrix is drawn.

The rescaled edge statistics of each corner $G_L$ converge to those of the Airy model \cite{Tracy:1999}, so we define the rescaled Hamiltonians
\begin{equation}\label{eq:HL}
H_L=\left(\frac{2}{u_L}\right)^{2/3}L^{1/6}\left(2\sqrt L\mathbf 1_L-G_L\right),
\end{equation}
whose eigenvalues are the energies measured inwards from the spectral edge, rescaled so that the edge is the Airy model at $e^{S_0}=u_L$. The corresponding thermal partition function is
\begin{equation}\label{eq:ZL}
Z_L(\beta)=\Tr e^{-\beta H_L}.
\end{equation}

The eigenvalues of nearby corners are strongly correlated, since adding one row and one column changes the spectrum only slightly. For nested GUE corners, edge correlations decay once the rank separation $k$ becomes much larger than $L^{2/3}$ \cite{Forrester:2011}. A change in rank by $k\ll L$ corresponds to a change in $u$ by $\Delta u\simeq \frac{k}{L}$. Thus, the edge correlation scale becomes
\begin{equation}
    \Delta u_{\text{edge}}\sim L^{-1/3}=e^{-u/3}.
\end{equation}
The scale is exponentially small in $u$, while $e^{-S_0}=1/u$ varies only algebraically. We can therefore average over windows $w(u)$ of width
\begin{equation}
    e^{-u/3}\ll w(u)\ll u^{-P},
\end{equation}
for every fixed $P>0$.

We choose an exponentially shrinking window
\begin{equation}\label{eq:window}
    w_\eta(u)=e^{-\eta u},\quad \text{ for } \quad 0<\eta<\frac{1}{6}.
\end{equation}
Any $\eta<1/3$ would make the statistical error at a given $u$ vanish faster than any power of $1/u$. However, the stronger restriction allows us to control the error uniformly in $u$.
The Mellin average is independent of the specific choice of window.

For a set $B$ of $n$ thermal boundaries, with inverse temperatures $\beta_a$ for $a\in B$, we consider the product of partition functions at a fixed corner
\begin{equation}\label{eq:FBL}
F_{B,L}=\prod_{a\in B} Z_L(\beta_a).
\end{equation}
We smear it with a fixed window profile $\varphi$, a smooth nonnegative function supported on $[-1,1]$ with $\int\varphi=1$, weighting each rank by its spacing as in \eqref{eq:MFB(s)}
\begin{equation}\label{eq:Fbar}
    \bar F_{B,\eta}(u)= \sum_L c_L(u) F_{B,L}, \quad c_L = \frac{u_{L+1}-u_L}{w_\eta(u)}\varphi\left( \frac{u_L-u}{w_\eta(u)}\right).
\end{equation}
This is a weighted average of the corners whose $u_L$ lies within a distance $w_\eta(u)$ of $u$.

The reason why this average works is that the effective number of independent samples grows superpolynomially with $u$, making the statistical error smaller than every power of $1/u$, so an asymptotic series is extractable. A window of width $w_\eta(u)$ contains approximately $Lw_\eta(u)$ corners, while the correlations extend over rank separations of $L^{2/3}$. The effective number of independent samples therefore scales as
\begin{equation}\label{eq:Neff}
    N_{\text{eff}}\sim \frac{Lw_\eta(u)}{L^{2/3}}=L^{1/3}w_\eta(u)=e^{(\frac{1}{3}-\eta)u}.
\end{equation}
Thus even though the window shrinks exponentially in $u$, the number of effectively independent samples grows exponentially.

All $n$-point correlation functions of the eigenvalues of nested GUE corners are determinants of a single kernel \cite{Nordenstam:2006}. Using this kernel, we derive in Appendix \ref{app:selfavg}, where all the estimates of this section are proven, the following bound on the connected correlator of these observables at corners separated by $k$ ranks, $\langle F_{B,L}F_{B,L-k}\rangle_{\GUE,c}=\langle F_{B,L}F_{B,L-k}\rangle_\GUE-\langle F_{B,L}\rangle_\GUE\langle F_{B,L-k}\rangle_\GUE$
\begin{equation}\label{eq:cov}
    |\langle F_{B,L}F_{B,L-k}\rangle_{\GUE,c}|\le Cu^A\min \left(1,\frac{L^{4/3}}{(1+k)^2}\right),\quad \text{for } \quad 0\le k\le L/2.
\end{equation}
Here $A$ is a fixed power and $C$ is independent of $L$ and $k$. The important feature is that this decays once $k\gg L^{2/3}$. Thus, summing over rank separations, $\sum_{k=0}^{L/2} |\langle F_{B,L}F_{B,L-k}\rangle_{\GUE,c}|\le Cu^AL^{2/3}$. Since our averaging window contains $Lw_\eta(u)$ corners, each contributing a normalized weight of order $\frac{1}{Lw_\eta(u)}$, this implies for the fluctuation $\delta\bar F_{B,\eta}=\bar F_{B,\eta}-\langle\bar F_{B,\eta}\rangle_\GUE$
\begin{equation}\label{eq:var}
    \braket{|\delta\bar F_{B,\eta}(u)|^2}_\GUE\le Cu^A \frac{L^{2/3}}{Lw_\eta(u)}=Cu^Ae^{-(\frac{1}{3}-\eta)u}.
\end{equation}

We must also check that the average converges to the correct mean. Since each corner $G_L$ has the ordinary GUE distribution, its rescaled edge spectrum converges to that of the Airy model. More precisely,
\begin{equation}\label{EFBL}
    \langle F_{B,L}\rangle_\GUE=m_B(u_L)+O(u^A_LL^{-2/3}),
\end{equation}
with the Airy moment $m_B$ defined in \eqref{eq:mB}. Because the window is exponentially narrow, averaging \eqref{EFBL} over the window gives
\begin{equation}\label{eq:meanbar}
    |\langle \bar F_{B,\eta}(u)\rangle_\GUE-m_B(u)|\le Cu^A(L^{-2/3}+w_\eta(u)).
\end{equation}
The two terms come from the finite-rank correction to \eqref{EFBL} and the change of $m_B$ across the window.
Therefore, both the variance of the rank average and the difference between its mean and the Airy moment are exponentially small in $u$. Together these estimates imply that for almost every draw $G_\infty$
\begin{equation}\label{eq:selfavg}
    \bar F_{B,\eta}(u)=m_B(u)+o(u^{-P}), \quad \forall P.
\end{equation}
Therefore the rank average reproduces the Airy moments to every order in $e^{-S_0}=1/u$. 

By the result of \cite{Kudler-Flam:2026dong}, $M_{F_B}(s)-M_{m_B}(s)$ is entire, so the Mellin residues with no window average give every coefficient of the Airy moments, and through the connected subtraction every fixed-topology amplitude $Z_{g,n}$ of topological gravity. The result holds order by order in the topological expansion and does not assert a non-perturbative completion.

$Z_L(\beta_1)Z_L(\beta_2)$ factorizes at every fixed $L$, but the rank average of a product is not the product of rank averages. Writing $\bar{Z}(\beta) = \sum_L c_L(u) Z_L(\beta)$ for the window average of one partition function
\begin{align}\label{eq:windowcov}
\begin{aligned}
\sum_L c_L(u)Z_L(\beta_1)Z_L(\beta_2)&-\bar{Z}(\beta_1)\bar{Z}(\beta_2)
\\
&\simeq \sum_L c_L(u) \bigg(Z_L(\beta_1)-\bar Z(\beta_1)\bigg) \bigg(Z_{L}(\beta_2)-\bar Z(\beta_2)\bigg),
\end{aligned}
\end{align}
up to the exponentially small amount by which the weights of \eqref{eq:Fbar} fail to sum to one. The right-hand side measures the connected correlation of the partition functions along the rank sequence. Its perturbative expansion reproduces the connected Airy correlator. In particular, the leading contribution is the cylinder, or double trumpet \eqref{eq:doubletrumpet}.
 This realizes the rank averaging resolution of the factorization puzzle proposed in \cite{Kudler-Flam:2026nzz}, without an ensemble of different microscopic theories.

The same estimates also hold when we complexify the inverse temperature and the time grows with the rank, which is needed for the plateau in Section \ref{sec:plateau}.
Define for fixed $\beta>0$ and $\tau> 0$,
\begin{equation}\label{eq:F2tau}
    F^{(2)}_{\tau,L}=\Big|Z_L(\beta+\i\tau u_L)\Big|^2.
\end{equation}
Its Mellin transform and window average $\bar F_{\tau,\eta}^{(2)}(u)$ are defined as in \eqref{eq:MFB(s)} and \eqref{eq:Fbar}, with the real time $T= \tau u_L $ changing with rank rather than remaining fixed.

The estimates underlying \eqref{eq:selfavg} extend to this observable at each fixed $\tau$. Indeed, $|Z_L(\beta+\i T)|\le Z_L(\beta)$ and likewise for its temperature derivative, so these bounds depend only on $\Re(\beta+\i T)=\beta$, not on $T$. Thus the one-corner estimate \eqref{EFBL} and the correlation estimate \eqref{eq:cov} remain polynomially controlled at $T=\tau u_L$. Across a window of width \eqref{eq:window}, the time itself changes by only $O(\tau w_\eta(u))$, whose effect is bounded using \eqref{eq:ZdZbound}. Writing
\begin{equation}\label{eq:m2tau}
    m_\tau^{(2)}(u)=\left\langle |Z_\Ai(\beta+\i\tau u;u)|^2\right\rangle_{\Ai},
\end{equation}
the same variance and mean estimates apply at $T = \tau u$. They give
\begin{equation}\label{eq:F2tau=m2tau+O}
    \bar F_{\tau,\eta}^{(2)}(u)=m_\tau^{(2)}(u)+o(u^{-P}),\quad \forall P
\end{equation}
for almost every draw and each fixed $\tau> 0$. As before, the window does not change the Mellin poles. 

\section{Gravity without an ensemble}\label{sec:determ}
\subsection{A deterministic tridiagonal matrix} \label{sec:Tridiag}
Since a typical draw of Section \ref{sec:singledraw} gives the gravitational amplitudes, we are led to ask whether such a matrix can be specified by a rule instead of a draw.
We consider a real symmetric tridiagonal matrix which couples only neighboring sites
\begin{align}\label{eq:Jinfty}
    G_\infty =\begin{pmatrix}
        a_1 & b_1 & & & & \\
        b_1 & a_2 &b_2 & & &\\
         & b_2 & a_3 & b_3 & &\\
          &  & b_3 & a_4 & \ddots &\\
           &  & & \ddots & \ddots&
    \end{pmatrix},\quad G_L=(G_\infty)_{1:L, 1:L}.
\end{align}

The GUE itself can be brought into tridiagonal form without changing its spectrum \cite{Dumitriu_2002}. In our normalization, and with the sites in reverse order, its diagonal entries $a_i$ are independent unit Gaussians and its off-diagonal entries are independent with $b_i = \chi_{2i}/\sqrt{2}$ where $\chi_{2i}$ is a chi variable with $2i$ degrees of freedom. At large $i$, $b_i \simeq \sqrt{i} +r_i/2$ with $r_i$ unit Gaussians. 

Let $\psi$ be an eigenvector of $G_L$ with eigenvalue $E$. The eigenvalue equation is 
\begin{equation}
    b_{i-1}\psi_{i-1}+a_i\psi_i+b_i\psi_{i+1}=E\psi_i,
\end{equation}
where $\psi_i$ is the $i^{th}$ component of the vector with $\psi_0$ and $\psi_{L+1}$ set to zero so that the same equation holds for the first and last rows. 

We first set $a_i=0$ and $b_i = \sqrt{i}$. The eigenvalue equation is the recurrence relation for the Hermite polynomials, so $\psi_i \propto \textrm{He}_{i-1}(E)/\sqrt{(i-1)!}$ and the eigenvalues of $G_L$ are the zeros of $\textrm{He}_L$. For $i$ close to $L$, the eigenvalue equation for $ 2\sqrt{L}-G_L$ is 
\begin{align}
    [( 2\sqrt{L}-G_L)\psi]_i \simeq \sqrt{i}(2\psi_i - \psi_{i+1}-\psi_{i-1})+2(\sqrt{L}-\sqrt{i})\psi_i,
\end{align}
where the first term is the hopping amplitude $\sqrt{i}$ times minus the discrete second derivative and the second term is a potential that grows as the hopping decreases away from the edge. 
Near the edge we write the eigenvector as a smooth function of the rescaled distance to the corner
\begin{align}
     \psi_i = f(x), \quad x = ({L+1-i})L^{-1/3}
     \label{eq:edgescaling}
\end{align}
with $f(0) = 0$. Expanding in $L^{-1/3}$, both terms are of order $L^{-1/6}$
\begin{align}
     \sqrt{i}(2\psi_i - \psi_{i+1}-\psi_{i-1}) \simeq -L^{-1/6}f''(x), \quad 2(\sqrt{L}-\sqrt{i})\psi_i \simeq L^{-1/6}xf(x),
\end{align}
so $L^{1/6}(2\sqrt{L}-G_L)$ becomes the Airy operator $-\partial_x^2 + x$. Its eigenfunctions are $\Ai(x-\xi)$ and the boundary condition makes its eigenvalues $\xi$ the zeros of $\Ai(-\xi)$. At large $\xi$ these have the same density of states as the Airy model, but they do not have its fluctuations.

We now restore the fluctuations of the tridiagonal GUE, unit Gaussian diagonal entries $a_i$ and fluctuations $r_i/2$ of the off-diagonal entries. For wavefunctions that vary slowly with $i$, $\psi_{i+1}\simeq\psi_i$, so a fluctuation of the off-diagonal entry $b_i$ acts like the same fluctuation added to the diagonal entries at sites $i$ and $i+1$. Site $i$ therefore feels the noise $a_i + (r_{i-1}+r_i)/2$. If we sum this noise over sites within $x L^{1/3}$ of the edge, we get a random walk
\begin{align}
    L^{-1/6} \sum_{L + 1 - xL^{1/3} \leq j \leq L}\left(a_j+ \frac{r_{j-1}+r_j}{2}\right) \simeq \sqrt{2}B(x)
\end{align}
Its derivative is white noise $\braket{B'(x)B'(y)} = \delta(x-y)$. Together with the Airy operator, this gives a particle in a linear potential plus white noise, which is the stochastic Airy operator
\begin{align}
    L^{1/6}(2\sqrt{L}-G_L) \rightarrow -\partial_x^2 + x+\sqrt{2}B'(x)
\end{align}
The resulting eigenvalues have the same joint statistics as the eigenvalues $\xi_j$ of the Airy model of Section \ref{sec:topgrav} \cite{Ram_rez_2011,gorin2016stochasticairysemigrouptridiagonal}. 

Deterministic entries must therefore look like this noise on the scale of $L^{1/3}$ sites. We use the definitions \eqref{eq:HL} and \eqref{eq:FBL} of Section \ref{sec:singledraw}, now with $G_L$ the corner of the matrix \eqref{eq:Jinfty}.
Our target is the Airy moment $m_B(u)$ in \eqref{eq:mB}, for every fixed number of boundaries at positive temperatures.

We now replace the two Gaussian sequences with deterministic functions
\begin{align}
    a_i = -i^{-1/6}V(y_i),\quad b_i = \sqrt{i}-\frac{1}{2}i^{-1/6}W(y_i), \quad y_i = \frac{3}{2}i^{2/3}.
\end{align}
Because $dy_i/di = i^{-1/3}$, the site at $x = (L+1-i)L^{-1/3}$ is at $y_{L+1}-y_i \simeq x$ and $(L/i)^{1/6} \simeq 1$.
The off-diagonal term acts on slowly varying wavefunctions as the potential $-i^{-1/6}W(y_i)$, so
\begin{align}
    L^{1/6}(2\sqrt{L}-G_L)\simeq -\partial_x^2+x+V(y_{L+1}-x)+W(y_{L+1}-x), \quad \psi(0) = 0,
\end{align}
and $V$ and $W$ must each look like white noise for this to mimic the stochastic Airy operator.

We now build the two deterministic functions using standard properties of primes. At each $y$, let $m$ be the largest integer with $y\geq e^{(8m)^3}$, or $m = 1$ if there is none, and set $\Omega = e^m$ and $Q = 2^{(8m)^2}$.
Before pruning, the functions are
\begin{align}
\begin{aligned}
    V_0(y) = \sum_{Q<p< eQ}\alpha_p\cos(\omega_p y),\quad W_0(y) = \sum_{4Q<p< 4eQ}\alpha_p\cos(\omega_p y),\\ \alpha_p = \sqrt{\frac{2\Omega\log p}{\pi p }\left(1-\frac{\omega_p}{\Omega} \right)},
\end{aligned}
\end{align}
where the sums are over primes $p$, with frequencies $\omega_p = \Omega \log (p/Q)$ in $V_0$ and $\omega_p = \Omega \log (p/4Q)$ in $W_0$. The factor of $e$ makes the frequencies fill $[0,\Omega] $ while the factor of $4$ in the $W_0$ sum is present so that the two sums are over distinct primes. Both sums are bounded by $\sum_p\alpha_p \lesssim \sqrt{\Omega Q}\ll y$, so the off-diagonal entries stay close to $\sqrt{i}$.

We have made these particular choices for the following reasons which we will see more explicitly shortly. The frequencies are chosen to be logarithms of primes, so that by unique factorization, no combination of phases cancels. This is what makes the average over ranks behave like an average over independent angles. The weight $(\log p)/p$ in $\alpha_p^2$ is chosen to make the frequencies uniformly dense in $[0,\Omega]$ by the prime number theorem, so that the noise is white up to the cutoff $\Omega$. The prefactor of $2\Omega/\pi$ normalizes the noise to unit strength and the factor of $(1-\omega_p/\Omega)$ softens the cutoff so that the two-point function that we study below is positive. $\Omega$ is taken to be $e^m$ because removing the smoothing changes the partition functions by at most $\Omega^{-c}$ for any $c < 1$, which needs to be smaller than every power of $1/u$. The prime number theorem at scale $Q = 2^{(8m)^2}$ resolves frequency spacings of order one, and the threshold $y\geq e^{(8m)^3}$ makes $\sqrt{y} \geq Q^{4m}$, so a window of ranks can effectively average products of up to $2m$ phases.

Writing $V_0(y_{L+1}-x) = \sum_p \alpha_p\cos(\omega_p y_{L+1}-\omega_p x)$ and likewise for $W_0$, a change of rank moves the edge position $y_{L+1}$ at fixed $x$, so the rank enters only through the phases $\theta_p = \omega_p y_{L+1}$, and an average over ranks is an average over these phases.
A product of phases oscillates with frequency
\begin{align}
    \sum_p \nu_p \omega_p = \Omega \log\left(\prod_p p^{\nu_p}Q^{-\sum_p\nu_p} 4^{-\sum_{p>4Q}\nu_p}\right),
\end{align}
for integers $\nu_p$. The argument of the logarithm is a ratio of two integers, made of the odd primes from the sums and powers of two. These are different unless every $\nu_p$ vanishes because no product of odd primes is a power of two. Therefore, no frequencies vanish.

Moreover, the frequencies cannot be too small.
For a product of $d$ phases
both integers are smaller than $(4eQ)^d$ and two distinct integers of that size must differ by a factor of at least $1+(4eQ)^{-d}$, so 
\begin{align}
    |\sum_p \nu_p \omega_p|\gtrsim \Omega (4eQ)^{-d} \label{eq:cl-freqgap}.
\end{align}
Moving from rank $L$ to $L+1$ moves the edge position $y_{L+1}$ by $\sim L^{-1/3}$. To average out a frequency $\lambda$, we need $y_{L+1}$ to range over a length larger than $1/|\lambda|$.
We take this length to be $\sqrt{y}$, which is about $\sqrt{y}L^{1/3}\sim L^{2/3}$ consecutive ranks and so fits well within the $\sim L w_\eta(u)$ ranks in the averaging window of Section \ref{sec:singledraw}. By \eqref{eq:cl-freqgap}, a length $\sqrt{y}\geq Q^{4m}$, which the threshold $y\geq e^{(8m)^3}$ guarantees, is more than enough for every product of up to $2m$ phases. The error of this averaging can be of order $Q^{-m}$, so to this order, the phases behave as independent uniform angles.

With independent uniform phases, $V_0$ and $W_0$ are sums of many small independent terms and thus approximately Gaussian. The two functions are independent of one another because they are constructed from different primes. Each has the two-point function
\begin{align}
\begin{aligned}
    \braket{V_0(y) V_0(y+z)}_\theta &= \frac{\Omega}{\pi}\sum_{Q<p<eQ} \frac{\log p}{p}\left(1-\frac{\omega_p}{\Omega}\right)\cos(\omega_p z) \\
    &\simeq \frac{1}{\pi} \int_0^\Omega \d\omega\, \left(1-\frac{\omega}{\Omega}\right)\cos(\omega z) = 2 \frac{\sin^2(\Omega z/2)}{\pi\Omega z^2}.
\end{aligned}
\end{align}
Here $\braket{\cdot}_\theta$ is the average over independent uniform phases, which by the above equals the average over ranks up to errors of order $Q^{-m}$. The approximate equality in the second line is the prime number theorem, which states that with weight $\log p/p$, the frequencies $\omega_p =\Omega \log (p/Q)$ fill the interval $[0,\Omega]$ uniformly. The uniformity is needed down to frequency spacings of order one, which means intervals of relative width $e^{-m}$ in $ p$. 
The prime number theorem with its error term,
\begin{align}
    \sum_{p\leq x} \log p = x + O(x e^{-c_{\mathrm{PNT}}\sqrt{\log x}}),
\end{align}
provides this. For $x \sim Q = 2^{(8m)^2}$ the relative error is $e^{-8c_{\mathrm{PNT}}\sqrt{\log 2} m}$, smaller than the $e^{-m}$ for the known value of $c_{\mathrm{PNT}} \sim 0.8274$ \cite{JohnstonYang2023}. The limiting two-point function is positive and integrates to one, so $V_0$ and $W_0$ are independent white noises smoothed over a distance $1/\Omega$ in $y$.

Rare alignments of the phases can make $V_0$ and $W_0$ large enough to dominate partition functions. 
We prune each function on intervals $I_n =[n,n+1)$
\begin{align}
    V(y) = \begin{cases}
        V_0(y), &|\int_{y'}^{y''}\d s\, V_0(s)|\leq C\sqrt{m} ~ \textrm{for all }  y',y''\in I_n
        \\
        0, & \textrm{otherwise}
    \end{cases},
\end{align}
and similarly for $W$, where $C$ is a large constant. For $|y'-y''|<1$ at most one integer $n$ lies between $y'$ and $y''$, so the integral splits into two pieces, each at most $C\sqrt{m}$, so the potential then satisfies $|\int_{y'}^{y''}\d y\, V|\leq 2C\sqrt{m}$ whenever $|y'-y''|<1$. If we write $V = \bar V+ g'$ where $\bar V(y) = \int_y^{y+1}V$ and $g(y) = -\int_0^1 \d s \int_y^{y+s}V$, then
\begin{align}
   \left| \int V |\psi|^2 \right|=\left| \int \bar{V}|\psi|^2 -\int g \partial_y |\psi|^2 \right|\leq 2C\sqrt{m} + 4C\sqrt{m} \left(\int   |\partial_y\psi|^2\right)^{1/2},
\end{align}
because both $\bar V$ and $g$ are bounded by $2C\sqrt{m}$.
The same holds for $W$, so for normalized $\psi$
\begin{align}
  \left|\int \d y\, (V+W) |\psi(y)|^2\right| \leq \frac{1}{2}\int \d y\, |\partial_y \psi|^2 + O(m),
\end{align}
so the noise can lower the energy of a state by at most half its kinetic energy plus $O(m)$
\begin{align}
    -\partial_x^2 + x + V+ W\geq -\frac{1}{2}\partial_x^2 + x-O(m).
\end{align}
With $t_a=\beta_a(2/u)^{2/3}$, we have $t_a m \rightarrow 0$, so each partition function is at most a constant times that of $-\tfrac{1}{2}\partial_x^2 + x$, which is of order $t_a^{-3/2} \sim u$.

The integral $\mathcal{I}$ of $V_0$ or $W_0$ over an interval $[y',y'']$ of length $\ell\leq 1$ has variance 
\begin{align}
    \braket{\mathcal{I}^2}_\theta = \int_{y'}^{y''}\d y\int_{y'-y}^{y''-y}\d z\,\braket{V_0(y)V_0(y+z)}_\theta \leq \ell\int \d z\,\braket{V_0(y)V_0(y+z)}_\theta = \ell \leq 1,
\end{align}
where the inequality follows from the positivity of the two-point function, up to corrections that the prime number theorem makes negligible.
The pruning is thus extremely rare because the threshold $C\sqrt{m}$ comprises many standard deviations. The $(2m)^{th}$ moment of such an integral is a polynomial in the phase factors of degree $2m$, so its average over ranks equals its average over uniform phases, which is at most $(2m-1)!!$. 
For a single integral, Markov's inequality applied to $\mathcal{I}^{2m}$ gives
\begin{align}
    \P_\theta(|\mathcal{I}|> C\sqrt{m}) \leq \frac{\braket{\mathcal{I}^{2m}}_\theta}{(C\sqrt{m})^{2m}}\leq \frac{(2m-1)!!}{(C^2m)^m}\leq \left( \frac{2}{C^2}\right)^m.
\end{align}
Because $V_0$ varies only on a scale of order $1/\Omega$, requiring this for all $y',y''\in I_n$ amounts to approximately $\Omega^2 = e^{2m}$ pairs, which only changes the $2/C^2$ to $2e^2/C^2$, so for sufficiently large $C$ the fraction $\varepsilon$ of pruned intervals is exponentially small in $m$.

The energy bound also holds with the noise multiplied by any coupling $|v|\leq 2$, and the product of partition functions
\begin{align}
    \mathfrak{Z}(v) = \prod_{a \in B}\Tr e^{-t_a(-\partial_x^2 + x+v (V+W))}= \sum_{q\geq 0}\mathfrak{Z}_q v^q
\end{align}
is analytic and bounded by a power $u^A$ for $|v|\leq 2$. The Taylor coefficients are bounded by Cauchy's estimate, $|\mathfrak{Z}_q|\leq u^A2^{-q}$, which gives
\begin{align}
    |\mathfrak{Z}(1)-\sum_{q\leq m}\mathfrak{Z}_q|\leq u^A 2^{-m}.
\end{align}
Each $\mathfrak{Z}_q$ is a polynomial of degree $q$ in $V$ and $W$. 
Up to errors exponentially suppressed in $m$, $\mathfrak{Z}$ depends only on $V$ and $W$ in the edge region
\begin{align}
    y_{L+1}-X \leq y \leq y_{L+1},\quad X = \frac{m}{\min_a t_a}\sim mu^{2/3}.
\end{align}
If no interval in this edge region is pruned, then $V = V_0$ and $W= W_0$ there. 
Each value of $V_0$ and $W_0$ there is linear in the phase factors, so the truncation $\sum_{q\leq m}\mathfrak{Z}_q$ is a polynomial of degree $m$ in them. The polynomial is not exactly the same at every rank because the edge operator shifts slightly across the window, but this changes its coefficients only by a power of $u$ times $L^{-1/6}$. The rank average of this polynomial therefore equals its average over independent uniform phases up to an error of order $Q^{-m/2}$ from the frequency gap and a power of $u$ times $L^{-1/6}$ from the change in the coefficients. The ranks whose edge region contains a pruned interval are a fraction $(X+1)\varepsilon$ of all ranks and so change the rank average only by an amount exponentially small in $m$. Uniform phases give the same moments of $V_0$ as Gaussian noise, except for terms in which the same prime appears in two different pairs. Those are rare, leading to a negligible $O((\log Q)/Q)$ error.
The rank average is therefore the average over independent Gaussian $V$ and $W$ smoothed over a distance $1/\Omega$.

We now must identify this Gaussian average with the Airy moment. The Gaussian model differs from the tridiagonal GUE in two ways. Its noise is smoothed over a distance $1/\Omega$, and its off-diagonal fluctuations are Gaussian rather than chi distributed. We first remove the smoothing. On longer scales than $1/\Omega$, the two noises agree because they have the same integrated strength. In Fourier space, with $B'(x)$ the white noise of the stochastic Airy operator, the two-point function above gives
\begin{align}
       \int \d z\, e^{\i kz}\braket{V_0(y)V_0(y+z)}_\theta = \max\left(1-\frac{|k|}{\Omega},0\right),\quad \int \d z\, e^{\i kz}\braket{B'(x)B'(x+z)} = 1,
\end{align}
so $V$ and $W$ differ from the GUE noise at short wavelengths. A Fourier component $\delta \cos(kx)$ of the noise $V$ or $W$ that oscillates much faster than an edge wavefunction varies averages out at leading order. At second order, it shifts the energy of the wavefunction by
\begin{align}
    \Delta E \simeq -\frac{\delta^2}{2k^2}.
\end{align}
Relative to the GUE noise, the squared amplitude $\delta^2$ of each Fourier component of $V$ and $W$ at wavenumber $k$ is reduced by the fraction
\begin{align}
        1-\max\left(1-\frac{|k|}{\Omega},0\right)=\min\left(\frac{|k|}{\Omega},1\right).
\end{align}
Adding the missing fluctuations back, from wavenumbers of order the inverse width of the edge wavefunctions upward, changes the moments of the partition functions by
\begin{align}
     \int_1^\infty \min\left(\frac{k}{\Omega},1\right)\frac{\d k}{k^2}=\int_1^\Omega \frac{k}{\Omega}\frac{\d k}{k^2}+\int_\Omega^\infty\frac{\d k}{k^2}=\frac{\log\Omega+1}{\Omega}\lesssim \Omega^{-c}, \quad c<1 .
\end{align}

Next we replace the Gaussian off-diagonal entries by the exact ones in the tridiagonal GUE. The difference is suppressed in $i$
\begin{align}
        b_i^G=\sqrt{i}+\frac{r_i}{2},\quad b_i^{\GUE}=\frac{\chi_{2i}}{\sqrt2}=\sqrt{i}+\frac{r_i}{2}+O\left(\frac{1+r_i^2}{\sqrt{i}}\right).
\end{align}
At the edge $i\simeq L$, so each off-diagonal entry changes by $O(L^{-1/2})$, and the partition functions change by a power of $u$ times $L^{-1/3}$. The resulting matrix is thus equivalent to the tridiagonal GUE. Every corner of the tridiagonal GUE has exactly the GUE spectrum, so the GUE averages of its partition functions approach the Airy moments at the rate 
$u^AL^{-2/3}$ of \eqref{EFBL}.

At the edge $y \simeq \frac{3}{2}L^{2/3}$, so $m \simeq \frac{1}{8}(\frac{2}{3}u)^{1/3}$. Every error above is of order $e^{-cu^{1/3}}$ or smaller, so
\begin{align}
    \bar{F}_{B,\eta}(u) = m_B(u) + O(u^A e^{-c u ^{1/3}}).
\end{align}
This is smaller than any power of $1/u$, so the Mellin residues of $F_B$ reproduce every coefficient of the large-$u$ expansion of $m_B(u)$, and the connected subtraction gives all connected amplitudes of topological gravity. 

\subsection{A dense deterministic family}\label{sec:quasirandom}
We now give a fully deterministic family of dense Hermitian matrices built from rapidly oscillating phases. The construction is less economical than the tridiagonal one and does not give nested corners, but it is instructive because the mechanism can be seen one Fourier mode at a time, and it is the deterministic construction for which we also obtain the plateau in Section \ref{sec:plateau}.

As in Section \ref{sec:Tridiag}, the entries are built from prime phases. Here, however, the phases also move continuously with $u$ through a rapidly growing function $\mathcal{T}(u)$, so no oscillating Fourier mode in the phases contributes a Mellin pole.

For each $L$, give each independent entry $L^3$ distinct phases and write, for $i<j$,
\begin{equation}\label{eq:Gij}
    D_{ij}(\theta)=\frac{1}{L^{3/2}}\sum_{\alpha=1}^{L^3}e^{\i\theta_{ij\alpha}},\quad
    D_{ii}(\theta)={\frac{\sqrt{2}}{L^{3/2}}}\sum_{\alpha=1}^{L^3}\cos{(\theta_{ii\alpha})},\quad D_{ji}(\theta)=\overline{D_{ij}(\theta)}.
\end{equation}

If the phases were independently uniform, the entries would have zero mean and the GUE variances, 
\begin{align}
    \braket{|D_{ij}|^2}_\theta = \frac{1}{L^3}\sum_{\alpha,\alpha'}\braket{e^{\i(\theta_{ij\alpha}-\theta_{ij\alpha'})}} = 1, \quad \braket{D_{ii}^2}_{\theta} = \frac{2}{L^3}\sum_\alpha \braket{\cos^2 \theta_{ii\alpha}}_\theta = 1,
\end{align}
and would approach Gaussians as $L$ grows. We do not choose the phases randomly, however. Assign a different prime $p_{ij\alpha}$ to every phase, in a fixed enumeration of the first $L^4(L+1)/2$ primes, and prescribe 
\begin{equation}\label{eq:thetaijalpha}
    \theta_{ij\alpha}(u)=\T(u) \log p_{ij\alpha},\quad \T(u)=\exp(e^{8u}).
\end{equation}
At $u_L$, this produces a definite matrix $D_L=D(\T(u_L)\log p)$. In contrast to \eqref{eq:Jinfty}, $D_{L+1}$ is not required to contain $D_L$ as a corner. The phases, the number of summands, and the matrix size all change with $L$.

We have made these choices for the following reasons, though there is certainly freedom to change them in different directions. The $L^3$ phases make the entries very close to Gaussian. At the Heisenberg time, more than $L^{8/3}$ phases per entry suffice, and $L^3$ is the simplest such power. 
The extremely rapid clock $\T(u) = \exp(e^{8u})$ is chosen so that after integrating the Mellin transform by parts, every oscillating mode of the partition functions drops out. At $u_L$ its rate is $\T'\geq e^{L^8}$ while the amplitude of modes weighted by their inverse frequencies is at most $e^{O(L^{23/3}\log L)}$, and so we chose $8$ as the smallest integer exponent above this for simplicity.

On the interval $u_L\le u<u_{L+1}$, freeze $L$, the assigned primes, and the thermal rescaling, but let the phases move according to \eqref{eq:thetaijalpha}. Thus, for a set of thermal boundaries,
\begin{equation}
    F_B^\mathrm{ph}(u)= \prod_{a\in B} \Tr \exp \left[\beta_a\left(\frac{2}{u_L}\right)^{2/3}L^{1/6}\left(D(\theta(u))-2\sqrt{L}\textbf{1}\right)\right].
\end{equation}
Because the phases move continuously with $u$, the Mellin transform is the integral $M_{F_B^\mathrm{ph}}(s)=\int_1^\infty \d u\ u^{s-1} F_B^\mathrm{ph} (u)$, rather than the discrete sum \eqref{eq:MFB(s)}. For fixed $L$, the observable is an analytic function of finitely many phases. Its Fourier expansion has frequencies
\begin{equation}
    F_B^\mathrm{ph}(u)=\sum_hc_he^{\i\lambda_h\T(u)},\quad \lambda_h=\sum_j h_j \log p_j=\log\frac{A_h}{B_h},
\end{equation}
where $A_h,B_h$ collect the primes with positive and negative exponents, and $d_h = \sum_j |h_j|$ is the number of phase factors in the mode. As in Section \ref{sec:Tridiag}, unique factorization implies that $\lambda_h=0$ only when every $h_j=0$. The zero Fourier mode is exactly the average over independent uniform phases, and all other modes are genuine oscillations. The same counting as in \eqref{eq:cl-freqgap} gives, for $h\neq 0$, 
\begin{equation}
    |\lambda_h|\ge p_{\mathrm{max}}^{-d_h},
\end{equation}
where $p_{\mathrm{max}} = O(L^5\log L)$ is the largest of the $L^4(L+1)/2$ primes used, 
so frequencies cannot be anomalously small without involving many phase factors.

To control their sum, we note that the partition functions are analytic in the phases, so their Fourier coefficients decay exponentially. Shifting each angle $\theta_j$ by $-\i\rho\mbox{sgn}(h_j)$ in the integral for $c_h$, with $\rho = \log (ep_{\textrm{max}})$ chosen so that $e^{-\rho d_h}/|\lambda_h|\leq e^{-d_h}$ gives $|c_h| \leq Se^{-\rho d_h}$, where $S$ is the largest product of partition functions at the shifted angles.
Consequently,
\begin{equation}\label{eq:sumineq}
    \sum_{h\neq0}\frac{|c_h|}{|\lambda_h|}\le S\sum_{h}e^{-d_h}=S\coth(1/2)^{L^4(L+1)/2}.
\end{equation}
The price of this shift is large but controllable.
At the shifted angles each phase factor is at most $e^{\rho} = ep_{\textrm{max}} = O(L^5\log L)$, so each entry is at most $L^{3/2}e^\rho$ and the matrix is at most $L$ times that. With the coefficient $L^{1/6}$ in the exponent, $\log S = O(L^{23/3}\log L)$ for fixed thermal parameters.
The derivative $\T'(u)$ is larger than $\exp (L^8)$ throughout the rank interval. Integrating $u^{s-1}e^{\i\lambda_h\T(u)}$ by parts gains a factor of $1/(\lambda_h\T')$ for each nonzero mode, which therefore gives a total Mellin contribution smaller than $e^{-cL^8}$ on each sufficiently large rank interval. Thus
\begin{equation}\label{eq:MFph-MPiFph}
    M_{F_B^\mathrm{ph}}(s)- M_{\Pi _0F_B^\mathrm{ph}}(s) \quad \text{is entire,}
\end{equation}
where $\Pi_0$ means projection onto the zero Fourier mode. 

It remains to identify that zero mode. We expand each partition function in powers of the matrix. Up to a constant shift, its exponent is $t D$ with $t = \beta(2/u_L)^{2/3}L^{1/6}$ and
\begin{align}
    e^{tD} = \sum_q\frac{t^qD^q}{q!}.
\end{align}
Because the spectrum of $D$ ends near $2\sqrt{L}$ for typical phases, only the terms with $q$ of order $L^{2/3}$ matter \cite{Soshnikov:1999}.

Each entry is a sum of $L^3$ independent phases, so by the central limit theorem its moments, averaged over phases, are Gaussian up to a fourth cumulant 
\begin{align}
    \braket{|D_{ij}|^4}_\theta -2\braket{|D_{ij}|^2}^2_\theta = -L^{-3}
\end{align}
A product of degree $q$ contains $O(q^2)$ pairs of factors, so the relative correction is of order $q^2/L^3=O(L^{-5/3})$. Summing this expansion in powers of the matrix, with the appropriate positive-temperature bounds, gives the Gaussian moments of the partition functions up to a power of $u_L$ divided by a power of $L$. The exact GUE-to-Airy comparison then shows that the zero mode has the same large-$u$ expansion as $m_B(u)$. Together with \eqref{eq:MFph-MPiFph}, this produces the same Mellin residues as Section \ref{sec:Tridiag}. 

The same construction also controls the spectral form factor all the way up to the Heisenberg time, $T=\tau u_L$ with $\tau$ fixed, which we need in Section \ref{sec:plateau}. The coefficient multiplying the unscaled matrix is then complex and grows with rank,
\begin{equation}\label{eq:tL}
   t_L=(\beta+\i\tau u_L)\left(\frac{2}{u_L}\right)^{2/3}L^{1/6},\quad |t_L|=O(u_L^{1/3}L^{1/6}).
\end{equation}
Because $|t_L|$ is larger than the real-temperature coefficient $t$ by a factor of order $u_L$, this multiplies $\log S$ in \eqref{eq:sumineq} by at most a factor of order $u_L$. That is still far below the rate $\T'(u)\gtrsim e^{L^8}$ at which the phases turn, so the oscillating modes again give no Mellin poles.

The zero mode requires more care because at $T=O(u_L)$, taking absolute values term by term in the expansion in powers of the matrix would lose the cancellations of real-time evolution. Instead, we use the fourth cumulant directly, which is the first cumulant in which an entry differs from a complex Gaussian. 
To first order, each entry's fourth cumulant shifts the partition function by that cumulant times four derivatives with respect to the entry, each of which brings down a factor of $t_L$.
Because real-time evolution only contributes phases, these derivatives are bounded by the real-temperature moments.
Summing over the $L^2$ entries gives
\begin{equation}
    \left|\Pi_0F_\tau^{(2),\mathrm{ph}}-\left\langle F_{\tau,L}^{(2)}\right\rangle_\GUE\right|\le Cu_L^AL^2\frac{|t_L|^4}{L^3}=O\left(u_L^{A'}L^{-1/3}\right),
\end{equation}
where $F_\tau^{(2),\mathrm{ph}}$ is the dense-family version of \eqref{eq:F2tau}. Together with the Gaussian-to-Airy estimate \eqref{EFBL}, which holds along $\beta\pm \i\tau u$ with polynomial constants, this reduces the late-time Mellin data of the dense family to the Airy spectral form factor.

\section{Beyond fixed genus: the canonical plateau}\label{sec:plateau}

The fixed boundary results of Sections \ref{sec:singledraw} and \ref{sec:determ} recover the amplitudes of topological gravity. Here we explore whether the kinematics of the boundaries can grow with $u$, which is relevant to the spectral form factor. In particular, at times of order $e^{S_0}$, the discreteness of the spectrum implies that the spectral form factor will plateau. At these extreme times, all topologies become equally important.  
It was shown in \cite{Saad:2022kfe, Blommaert:2022lbh} that the {canonical} answer can nevertheless be obtained by resumming the ordinary gravitational amplitudes, and its higher-order corrections were determined in \cite{Okuyama_2023}. We show that the Mellin prescription extracts this resummed answer directly from the microscopic constructions, without first recovering its coefficient at every genus.

A familiar manifestation of the cylinder \eqref{eq:doubletrumpet} is the ramp of the spectral form factor $|Z_L(\beta+\i T)|^2$.
For any two-boundary quantity we write $f(\beta\pm \i T)\equiv f(\beta+\i T,\beta-\i T)$. Continuing the cylinder amplitude to $\beta_1=\beta+\i T$ and $\beta_2=\beta-\i T$, one obtains
\begin{equation}\label{eq:ramp}
    Z_{0,2}(\beta\pm \i T)=\frac{\sqrt{\beta^2+T^2}}{4\pi\beta}\sim\frac{|T|}{4\pi\beta},\quad |T|\gg \beta.
\end{equation}
This is precisely the linear ramp of the spectral form factor \cite{Saad:2018bqo}. The full Airy answer also contains the late-time plateau \cite{Saad:2022kfe,Okuyama_2023}
\begin{equation}\label{eq:sffairy}
\left\langle\big|Z_{\rm Ai}(\beta+\i T)\big|^2\right\rangle_\Ai=\big|\langle Z_{\rm Ai}(\beta+\i T)\rangle_\Ai\big|^2+\langle Z_{\rm Ai}(2\beta)\rangle_\Ai\operatorname{erf}\left(e^{-S_0}\sqrt{2\beta(\beta^2+T^2)}\right).
\end{equation}

We use the observable $F_{\tau,L}^{(2)}=\left|Z_L(\beta+\i\tau u_L)\right|^2$, with $\beta>0$ and $\tau=T/u_L$ held fixed as $L$ varies. For the single draw it enters the discrete transform \eqref{eq:MFB(s)} rank by rank, and for the dense family, it moves continuously with $u$ through the phases \eqref{eq:thetaijalpha}. Fixing $\tau$ rather than $T$ is essential since at fixed physical time the Mellin transform only 
recovers the familiar fixed-genus expansion.

Along $T = \tau u$, the smooth part of this observable is the Airy spectral form factor $m_\tau^{(2)}(u)$ of \eqref{eq:m2tau}, up to errors smaller than any power of $1/u$. For the single draw, this is \eqref{eq:F2tau=m2tau+O}. For the dense family, this is the estimate at the end of Section \ref{sec:quasirandom}, together with the absence of Mellin poles from the oscillating modes. The Mellin residues below are therefore those of $m_\tau^{(2)}(u)$ for both.

 At $T=\tau u$, the connected contribution is of order $u$, while the product of disks is only of order $u^{-1}$. The leading coefficient therefore comes entirely from the connected contribution
\begin{equation}
    m^{(2)}_\tau(u)=u\frac{\operatorname{erf}(\sqrt{2\beta}\tau)}{4\sqrt{\pi}(2\beta)^{3/2}}+O(u^{-1}).
\end{equation}
Since a coefficient of $u$ is minus the Mellin residue at $s=-1$, we obtain
\begin{equation}
-\underset{s=-1}{\operatorname{Res}}  M_{F_\tau^{(2)}}(s)=\frac{\operatorname{erf}(\sqrt{2\beta}\tau)}{4\sqrt{\pi}(2\beta)^{3/2}}.
\end{equation}
Thus a Mellin residue of a single fixed sequence reproduces the canonical ramp to plateau crossover.

For $\tau \sqrt{\beta}\ll 1$ the error function is approximately linear, giving $  u\tau/(4\pi \beta)=T/(4\pi \beta)$, precisely the large-time cylinder ramp \eqref{eq:ramp}. As $\tau$ increases, the error function approaches 1, and the growth saturates at the leading coefficient of $\langle Z_\Ai(2\beta)\rangle_\Ai$. Unlike a fixed-genus residue, because the time grows with $u$, this residue already combines contributions from infinitely many ordinary genera.
At small $\tau$, with $T=\tau u>0$,
\begin{equation}
    u\frac{\operatorname{erf}(\sqrt{2\beta}\tau)}{4\sqrt{\pi}(2\beta)^{3/2}}=\frac{T}{4\pi \beta}-\frac{T^3}{6\pi u^2}+\frac{\beta T^5}{10\pi u^4}+\cdots .
\end{equation}
These are the leading large-time pieces at successive ordinary genera. At fixed $T$, they occur at successively higher orders in $u^{-2}$, while at fixed $\tau$, they are all of order $u$. 

For the higher Mellin poles, substituting \eqref{eq:AiryDisk} into \eqref{eq:sffairy} gives
\begin{equation}\label{eq:E|Z|2}
     m^{(2)}_\tau(u)=\frac{ue^{8\beta^3/(3u^2)}}{4\sqrt{\pi}(2\beta)^{3/2}}\operatorname{erf}\left(\sqrt{2\beta \left(\tau^2+\frac{\beta^2}{u^2}\right)}\right)+\frac{e^{-2\beta\tau^2+2\beta^3/(3u^2)}}{16\pi u(\tau^2+\beta^2/u^2)^{3/2}}.
\end{equation}
The first term is the connected contribution. The second is exactly the product of the two one-point functions \eqref{eq:AiryDisk}. 

For fixed $\tau>0$, both terms admit an expansion in $u^{-2}$. The resulting powers $u,u^{-1},u^{-3},...$ determine the residues at $s=-1,1,3,...$ respectively
\begin{equation}
     m^{(2)}_\tau(u)\sim \sum_{r=0}^\infty u^{1-2r}\left[-\underset{s=2r-1} {\operatorname{Res}} M_{F_\tau^{(2)}}(s)\right].
\end{equation}
Here $r$ labels the expansion at fixed $\tau$ and is not a genus counting parameter.

At the first higher pole we find 
\begin{equation}
    -\underset{s=1}{\operatorname{Res}}  M_{F_\tau^{(2)}}(s)=\frac{(2\beta)^{3/2}}{12\sqrt{\pi}} \operatorname{erf}(\sqrt{2\beta}\tau)+\frac{\beta e^{-2\beta \tau^2}}{8\pi \tau}+ \frac{ e^{-2\beta \tau^2}}{16\pi \tau^3}.
\end{equation}
The first two terms give the connected contribution while the last comes from the product of disks. The same holds at the higher poles. The coefficients agree with the Airy $\tau$-scaling expansion of \cite{Okuyama_2023} order by order.\footnote{Their genus counting parameter and scaled time are both twice those used here.} What is new is that this entire expansion is extracted from the Mellin poles.

These poles also determine the corrections to the plateau height. At each fixed order, the product of disks vanishes as $\tau\to \infty$, while the error function approaches one. Consequently,
\begin{equation}
    \lim_{\tau\to\infty} \left[-\underset{s=2r-1} {\operatorname{Res}} M_{F_\tau^{(2)}}(s)\right]=\frac{1}{4\sqrt{\pi}(2\beta)^{3/2}}\frac{(8\beta^3/3)^r}{r!},\quad r=0,1,2,\dots
\end{equation}
These are precisely the expansion coefficients of the full smooth Airy plateau, $\langle Z_\Ai (2\beta)\rangle_{\Ai}$. The order of the limits is fixed: first $u\to\infty$ at fixed $\tau>0$, followed by $\tau\to \infty$ at each order. The result describes the smooth canonical spectral form factor, while a fixed finite matrix continues to exhibit late-time fluctuations. The inverse powers of $\tau$ in the higher corrections also show that this expansion is not uniform near $\tau=0$, where the fixed-time genus expansion provides the appropriate organization.

The plateau survives the averaging that removes individual oscillatory contributions because the phases of $Z$ and $\bar Z$ cancel in the product. From the one-point function \eqref{eq:AiryDisk}, 
\begin{equation}
    \left\langle Z_\Ai(\beta+\i\tau u;u)\right\rangle_{\Ai}=\frac{e^{-\beta \tau^2-3\pi \i/4}}{4\sqrt{\pi}\tau^{3/2}}u^{-1/2}e^{-\i\tau^3u/3}\left(1+O(u^{-1})\right).
\end{equation}
The one-point function has a rapidly oscillating phase and contributes no Mellin poles because each integration by parts lowers its power of $u$ by one. The product with its complex conjugate has no oscillating phase at all, producing exactly the second term of \eqref{eq:E|Z|2}. Connected correlations likewise contain pairings of opposite phases. In the dense family, this is visible as opposite Fourier frequencies combining into the zero mode of a product. In the single draw, it is expressed by the nonzero connected correlation along rank. 
The same reasoning should in principle extend to a microcanonical window as in \cite{Kudler-Flam:2026nzz,Kudler-Flam:2026dong}, with traces over a narrow energy window in place of those weighted by a Boltzmann factor.

\section{A rank-changing defect}\label{sec:defect}

So far, both boundaries of a wormhole have lived on the same corner. However, the nested corners of a Gaussian matrix studied in Section \ref{sec:singledraw} offer a richer structure. The two edges of different corners are individually Airy, but they are also correlated with one another. We can therefore put thermal boundaries on two different corners of this same draw and ask what their connected Mellin average gives. The answer is a simple extra weight in the double trumpet integral.

Consider two corners of ranks $L$ and $L-k$, each with its own edge coordinate measured from its own semicircle endpoint. Their joint edge statistics are described by the extended Airy kernel \cite{Forrester:2011, PrahoferSpohn:2002,Johansson:2003}, in which rank separation enters through $\sigma =k/(2L^{2/3})$. This correlation between ranks is a property of nested GUE corners and is not fixed by the eigenvalue statistics of a single corner. For example, \eqref{eq:edgescaling} suggests that the decorrelation in the tridiagonal case is on a scale of $k \sim L^{1/3}$.

The combination that enters the gravity amplitudes is
\begin{equation}
    \mu=\sigma\left(2e^{-S_0}\right)^{1/3}=\frac{k}{2L^{2/3}}\left(\frac{2}{u_L} \right)^{1/3}.
\end{equation}
There are three possible regimes
\begin{align}
    \mu\longrightarrow \begin{cases}
        0,\quad &k\ll L^{2/3}u_L^{1/3},\\
        \text{finite,} & k\sim L^{2/3}u_L^{1/3},\\
        \infty, & k\gg L^{2/3}u_L^{1/3}.
    \end{cases}
\end{align}
In the first, the two corners are indistinguishable to the cylinder, and in the last, the connected contribution between them vanishes. To keep a prescribed $\mu\ge0$ fixed as the base rank varies, we choose
\begin{equation}\label{eq:kmu(L)}
    k_\mu(L)=\bigg\lfloor 2\mu (u_L/2)^{1/3}L^{2/3}\bigg\rfloor,\quad r_\mu(L)=L-k_\mu(L).
\end{equation}
The rounding changes the scaled separation by less than any power of $1/u_L$. The two corners also have the same $e^{S_0}$ to all perturbative orders, since $u_{r_\mu(L)}^{-1}-u_L^{-1}=O_\mu(L^{-1/3}u_L^{-5/3})$. We consider an observable with partition function at different ranks
\begin{equation}
    F_{\mu,L}=Z_L(\beta_1)Z_{r_\mu(L)}(\beta_2).
\end{equation}
We average it over the base rank using the same window as in Section \ref{sec:singledraw}. Both corners move together, with $\mu$, rather than the integer separation $k$, held fixed.\footnote{The prescription is needed only for sufficiently large $L$, when $r_\mu(L)\ge 2$. Assigning arbitrary values at the finitely many earlier ranks changes the Mellin transform only by an entire function.} 

 Using the extended Airy kernel of \cite{Forrester:2011}, the connected density of one eigenvalue at $x$ on the first edge and one at $y$ on the second is
\begin{equation}\label{eq:rhoc}
    \rho_{\sigma}^c(x,y)=\int_0^\infty \d a\int_{-\infty}^0\d b\, e^{-\sigma (a-b)}\Ai(x+a)\Ai(x+b)\Ai(y+a)\Ai(y+b).
\end{equation}
Each $\Ai(x+a)$ is an eigenfunction of the Airy operator with eigenvalue $-a$. The integral over  $a>0$ runs over the states that make up the Airy kernel and the integral over $b<0$ runs over the state it leaves out. At $\sigma=0$, this is the usual connected density of a single Airy edge. The only effect of the rank separation is the $e^{-\sigma(a-b)}$ term which suppresses the pairs of modes that are separated by a large gap.

The thermal correlator integrates \eqref{eq:rhoc} against $e^{(2e^{-S_0})^{2/3}(\beta_1x+\beta_2y)}$ and each eigenvalue integral is
\begin{equation}\label{eq:Aiintegral}
    \int_\R \d x\, e^{tx}\Ai(x+a)\Ai(x+b)=\frac{1}{2\sqrt{\pi t}}\exp \left[\frac{t^3}{12}-\frac{t(a+b)}{2}-\frac{(a-b)^2}{4t}\right],\quad \text{for }\Re t>0
\end{equation}
We now rescale the modes by writing $a=(2e^{-S_0})^{1/3}v$ and $b=(2e^{-S_0})^{1/3}v'$ so that $\ell=v-v'>0$ becomes the length of the closed geodesic. Equation \eqref{eq:Aiintegral} splits into two parts, a Gaussian that, together with the rescaled measure, gives the trumpet factors  $Z_\tr(\beta,\ell)=(4\pi \beta)^{-1/2}e^{-\ell^2/(4\beta)}$, and a dressing term that goes to $1$ as $e^{S_0}\to\infty$. The rank separation factor becomes $e^{-\sigma(a-b)}=e^{-\mu \ell}$ which is why our $\mu$ is the natural variable.

At leading order in $e^{-S_0}$, the dressing is 1 and the integrand depends on $v,v'$ only through $\ell=v-v'$. For a fixed gap, the constraint $v>0>v'$ lets $v$ range over an interval of length $\ell$. This produces the gluing measure for the double trumpet,
\begin{equation}\label{eq:cylinder}
    Z_{0,2}^{(\mu)}(\beta_1,\beta_2)=\int_0^\infty \ell\, \d\ell\, Z_\tr(\beta_1,\ell)Z_\tr(\beta_2,\ell) e^{-\mu \ell}.
\end{equation}
At $\mu=0$, this is the cylinder $Z_{0,2}$ of \eqref{eq:doubletrumpet}. For $\mu>0$, trumpets and the gluing factors are unchanged, but the extra exponential $e^{-\mu \ell}$ suppresses long necks. This has the form of the weight of a line of tension $\mu$ wrapped on the closed geodesic, suggesting a rank-changing domain wall on the neck of the wormhole.

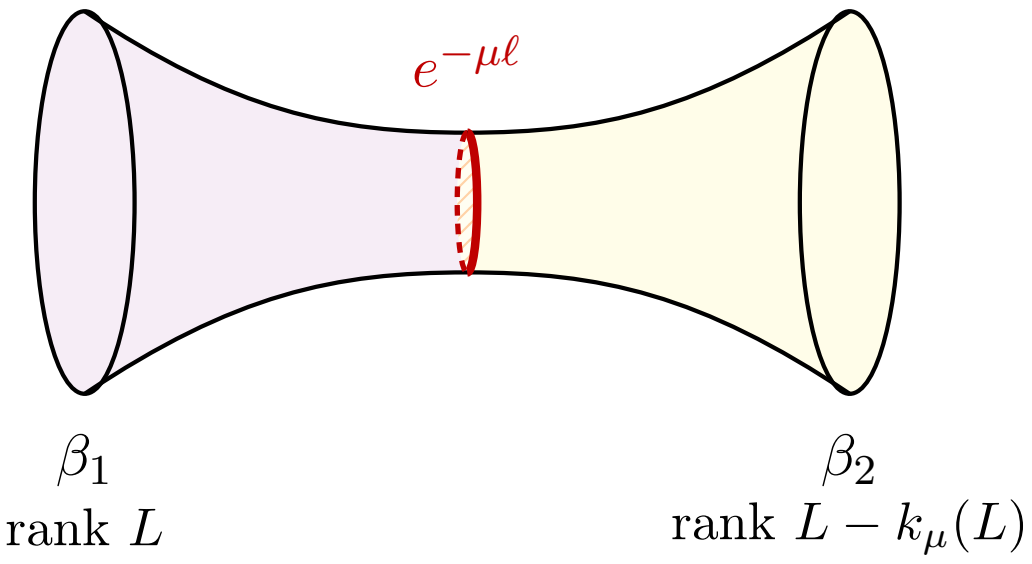
\begin{figure}
\centering
    \begin{tikzpicture}[scale=1.1]
 \def\wigl{(0,0) ellipse [x radius=0.3,y radius=1.15]}
 \def\wigr{(4.6,0) ellipse [x radius=0.3,y radius=1.15]}
 \fill[violet!7] \wigl;
 \fill[violet!7] (0,1.15) .. controls (0.9,0.55) and (1.5,0.42) .. (2.3,0.42)
   arc[start angle=90,end angle=270,x radius=0.06,y radius=0.42]
   .. controls (1.5,-0.42) and (0.9,-0.55) .. (0,-1.15) -- cycle;
 \fill[yellow!10] \wigr;
 \fill[yellow!10] (4.6,1.15) .. controls (3.7,0.55) and (3.1,0.42) .. (2.3,0.42)
   arc[start angle=90,end angle=-90,x radius=0.06,y radius=0.42]
   .. controls (3.1,-0.42) and (3.7,-0.55) .. (4.6,-1.15) -- cycle;
 \fill[yellow!6] (2.3,0) ellipse [x radius=0.06,y radius=0.42];
 \fill[pattern=north east lines,pattern color=orange!35] (2.3,0) ellipse [x radius=0.06,y radius=0.42];
 \draw[thick] \wigl;
 \draw[thick] \wigr;
 \draw[thick] (0,1.15) .. controls (0.9,0.55) and (1.5,0.42) .. (2.3,0.42)
              .. controls (3.1,0.42) and (3.7,0.55) .. (4.6,1.15);
 \draw[thick] (0,-1.15) .. controls (0.9,-0.55) and (1.5,-0.42) .. (2.3,-0.42)
              .. controls (3.1,-0.42) and (3.7,-0.55) .. (4.6,-1.15);
 \draw[line width=1.6pt,red!75!black] (2.3,0.42) arc[start angle=90,end angle=-90,x radius=0.06,y radius=0.42];
 \draw[line width=1.0pt,red!75!black,dash pattern=on 2pt off 1.5pt] (2.3,0.42) arc[start angle=90,end angle=270,x radius=0.06,y radius=0.42];
 \node at (0,-1.55) {$\beta_1$};
 \node at (4.6,-1.55) {$\beta_2$};
 \node[font=\small] at (0,-1.95) {rank $L$};
 \node[font=\small] at (4.6,-1.95) {rank $L-k_\mu(L)$};
 \node[red!75!black] at (2.3,0.85) {$e^{-\mu\ell}$};
\end{tikzpicture}
    \caption{The two-boundary wormhole between corners of rank $L$ and $L-k_\mu(L)$. The trumpets are unchanged, and the closed geodesic of length $\ell$ joining them carries the weight $e^{-\mu \ell}$, as for a line of tension $\mu$.}
\label{fig:dwcyl}
\end{figure}

For fixed $\ell$, we can also keep the dressing term which depends only on $v+v'$ ranging over $(-\ell,\ell)$, and integrating it gives 
\begin{equation}\label{eq:Airy2correlator}
    \sum_{g\ge0}Z^{(\mu)}_{g,2}(\beta_1,\beta_2)=\int_0^\infty \ell\, \d\ell\, Z_\tr(\beta_1,\ell)Z_\tr(\beta_2,\ell) e^{-\mu \ell} e^{{e^{-2S_0}(\beta_1^3+\beta_2^3)/3}}\frac{\sinh\!\left(e^{-S_0}(\beta_1+\beta_2)\ell\right)}{e^{-S_0}(\beta_1+\beta_2)\ell}.
\end{equation}
As $e^{S_0} \rightarrow \infty$ the last two factors go to one, leaving the cylinder \eqref{eq:cylinder}, and expanding them in $e^{-2S_0}$ gives the higher genus terms.

We now connect this continuum calculation to the single draw. Let $m_\mu(u)$ be the full extended-Airy two-boundary moment with scaled separation $\mu$, which is \eqref{eq:Airy2correlator} plus the product of the two Airy one-point functions. 
The mean of $F_{\mu,L}$ follows from the same estimates as for a single corner, which we give in Appendix \ref{app:selfavg}.
The one difference is that the separation $\sigma_L=k_\mu(L)/(2L^{2/3})$ grows as $u_L^{1/3}$, rather than staying fixed. This growth is slow,
so the finite-rank corrections to the extended Airy kernel are still suppressed by a power of $L$, and
 \begin{equation}
     \langle F_{\mu,L}\rangle_\GUE=m_\mu(u_L)+O(L^{-1/3}u_L^A).
 \end{equation}

Together with the correlation length $L^{2/3}$, a pair of corners spans a rank range of width
$d_L=L^{2/3}+k_\mu(L)=O(u_L^{1/3} L^{2/3})$.
Pairs whose ranks differ by $j \lesssim d_L$ are strongly correlated, with
$|\langle F_{\mu,L}F_{\mu,L-j}\rangle_{\GUE,c}|\le Cu^A$. 
Pairs farther apart decorrelate as in \eqref{eq:cov}, with $|\braket{F_{\mu,L}F_{\mu,L-j}}_{\GUE,c}|\leq Cu^A L^{4/3}/(j-k_\mu)^2$. Summing the two ranges,
 \begin{equation}
     \sum_{j=0}^{L/2}\bigg|\langle F_{\mu,L}F_{\mu,L-j}\rangle_{\GUE,c}\bigg|\le Cu^A \bigg(d_L+\frac{L^{4/3}}{d_L}\bigg)\le Cu^{A'}L^{2/3}.
 \end{equation}
This is the same bound as for a single corner, and it also holds
with the second factor conjugated for complex temperatures, so the window still contains exponentially many effectively independent pairs and the argument of Appendix \ref{app:window} applies unchanged.
For fixed $\mu$ and inverse temperatures $\Re \beta_1, \Re \beta_2>0$, it gives
\begin{equation}
    \bar F_{\mu,\eta}(u)=m_\mu(u)+o(u^{-P}), \quad \forall P
\end{equation}
for almost every draw. The same statement holds for each partition function separately, for $\bar{Z}(\beta_1)$ of Section \ref{sec:singledraw}, and for $\bar{Z}_\mu (\beta_2)= \sum_Lc_L(u)Z_{r_\mu(L)}(\beta_2)$, the average of $Z_{r_\mu(L)}(\beta_2)$ over the same base-rank window. Connected subtraction therefore yields
\begin{equation}\label{eq:defectconn}
    \bar F_{\mu,\eta}(u)-\bar{Z}(\beta_1)\bar{Z}_\mu(\beta_2)=\sum_{g\ge 0}Z^{(\mu)}_{g,2}(\beta_1,\beta_2)+o(u^{-P}), \quad \forall P.
\end{equation}
 Applying \eqref{eq:MFB(s)} to the raw sequence $F_{\mu,L}$ and subtracting the products of residues of transforms $M_{Z(\beta_1)}$ and $M_{Z_\mu(\beta_2)}$ of the sequences $Z_L(\beta_1)$ and $Z_{r_\mu(L)}(\beta_2)$, we obtain
\begin{equation}
    e^{2gS_0}Z_{g,2}^{(\mu)}(\beta_1,\beta_2)=-\underset{s=2g}{\operatorname{Res}}  M_{F_\mu}(s)-\sum_{\substack{s_1,s_2\ge -1\\ s_1+s_2=2g}}\operatorname{Res}_{s = s_1}M_{Z(\beta_1)}\operatorname{Res}_{s = s_2}M_{Z_\mu(\beta_2)}.
\end{equation}
In particular, the $s=0$ residue, after the connected subtraction, gives the defect-weighted double trumpet \eqref{eq:cylinder}. The higher residues give its two-boundary genus corrections. The factor $e^{-\mu \ell}$ is therefore recovered by Mellin averaging actual unequal corners of a single draw, not by an ensemble calculation in the limiting Airy model.

The effect of the separation is best seen in the spectral form factor. Since \eqref{eq:Aiintegral} holds for $\Re t>0$, we may set $\beta_1=\beta+\i T$ and $\beta_2=\beta-\i T$. Then the cylinder \eqref{eq:cylinder} becomes
\begin{equation}
    Z^{(\mu)}_{0,2}(\beta\pm \i T)= \frac{1}{4\pi\sqrt{\beta^2+T^2}}\int_0^\infty
\ell\, \d\ell\, \exp \left[-\frac{\beta \ell^2}{2(\beta^2+T^2)}-\mu \ell\right].
\end{equation}
 As $T$ grows, the trumpets admit longer necks, up to $\ell\sim T/\sqrt{\beta}$, and at equal ranks that is what would produce the ramp. Here, the domain wall cuts off lengths longer than $1/\mu$. Evaluating the integral
\begin{equation}
    Z^{(\mu)}_{0,2}(\beta\pm \i T)=\frac{\sqrt{\beta^2+T^2}}{4\pi \beta}\left[1-\sqrt{\pi}\zeta e^{\zeta ^2}\operatorname{erfc}(\zeta )\right],\quad \text{for }\zeta =\mu\sqrt{\frac{\beta^2+T^2}{2\beta}}.
\end{equation}
At $\mu=0$, the bracket equals $1$ and we recover the cylinder ramp \eqref{eq:ramp} of \cite{Saad:2018bqo}. At large $\zeta $, the bracket is $1/(2\zeta ^2)$ and the ramp switches off 
\begin{equation}\label{eq:Kpwrlaw}
    Z^{(\mu)}_{0,2}(\beta\pm \i T)\simeq \frac{1}{4\pi \mu^2|T|},\quad |T|\gg \max\left(\beta,\frac{\sqrt{\beta}}{\mu}\right)
\end{equation}
For $\mu\sqrt{\beta} \ll 1$, the cylinder contribution therefore rises linearly, turns over near $T \sim \sqrt{\beta}/\mu$, and then decays. 

The late decay is a power law rather than an exponential because $Z^{(\mu)}_{0,2}(\beta\pm \i T)$, as we have defined it, is a canonical quantity. Setting $\beta_{1,2}=\beta \pm \i T$ sums over all the energies of the edge with weight $e^{-2\beta E}$, and the effect of the domain wall depends on the energy. Had we instead defined the spectral form factor with a sufficiently narrow microcanonical energy window around a fixed positive energy $E$, as in \cite{Kudler-Flam:2026nzz,Kudler-Flam:2026dong}, the damping rate would be approximately constant across the window. At fixed energy $E$, the double cone of duration $T$ has a neck of length $\ell=2\sqrt{E}|T|$, so the domain wall weights it by $e^{-2\mu\sqrt{E}|T|}$, and the connected ramp in that window is damped at the positive decay rate $2\mu\sqrt{E}$. The canonical answer is the sum of these damped ramps over energies. Indeed, doing the integral explicitly, one can check that for $|T|\gg \beta$,
\begin{equation}\label{eq:K=intdE}
    Z^{(\mu)}_{0,2}(\beta\pm \i T)\simeq \int_0^\infty \d E\, e^{-2\beta E} \frac{|T|}{2\pi} e^{-2\mu\sqrt{E}|T|}.
\end{equation}
Each energy decays exponentially, but the rate $2\mu\sqrt{E}$ vanishes at the edge of the spectrum. At late times, the energies  $E\gtrsim (\mu T)^{-2}$ have decorrelated while the ones below this scale still contribute a ramp. Their shrinking weight is what produces the power law \eqref{eq:Kpwrlaw}.

The microcanonical damped ramp $|T|e^{-\Gamma |T|}$ in the integrand of \eqref{eq:K=intdE} is of the type that has appeared in recent works studying averaging and decorrelation scales \cite{Cotler:2022rud,Winer:2022myc}. At fixed energy $E$, we have
$|T|e^{-2\mu\sqrt{E}|T|}$. In \cite{Kudler-Flam:2026nzz}, this form was found in $\mathcal N=4$ super-Yang--Mills, where the double cone between $SU(N)$ and $SU(N+\delta N)$ carries probe D3-branes and $\Gamma\propto N\delta N$, and in random matrix theory, comparing a matrix with its projection onto a smaller subspace. In \cite{Kudler-Flam:2026dong}, it was also found in the Sachdev-Ye-Kitaev (SYK) model. Here, $\Gamma=2\mu \sqrt E$ is linear in the separation, as for the D3-branes. 

\section{Discussion}\label{sec:discussion}

We have demonstrated that the boundary dual of topological gravity need not be an ensemble, only a pseudorandom sequence of fixed theories. Mellin averaging over the rank of nested corners of a single draw from the GUE reproduces the expansion to all orders, with $\log L$ playing the role of $e^{S_0}$. For this single draw, factorization of partition functions is manifest at fixed rank, just as factorization is manifest for holographic CFTs at finite $N$. The wormholes arise from taking the large $L$ limit where they capture the correlations along the sequence of ranks. The erratic part discarded from the Mellin average plays the role of the half-wormhole contributions found for single members of the ensemble \cite{Saad:2021rcu}. This conclusion holds for deterministic families as well, which we demonstrated through two constructions using prime phases, so no randomness is needed at all, only some suitable notion of pseudorandomness. The correspondence with topological gravity went beyond fixed boundary and genus observables, with the plateau of the spectral form factor reproducible from Mellin residues. From the matrix side, we could calculate Mellin averages of connected correlators of observables at different ranks, which is not part of the usual definition of topological gravity. These gave results reminiscent of a rank-changing defect in the bulk separating the asymptotic boundaries.

It would be interesting to push this program to other theories described by matrix integrals, such as JT gravity and its dilaton gravity cousins. The tridiagonal construction suggests a natural route because the orthogonal polynomial recurrence relations for any double-scaled matrix model become an operator $-\partial_x^2 +u(x)$ with a potential fixed by the string equation. More ambitiously, it would be interesting to understand if there is an analog for three-dimensional gravity. 

\section*{Acknowledgments}
We thank Andreas Blommaert, Xi Dong, Ji Hoon Lee, Mykhaylo Usatyuk, and Edward Witten for discussions. JKF is supported by the Institute for Advanced Study and the National
Science Foundation under Grant PHY-2514611. The authors used the assistance of Claude and ChatGPT for development of arguments and proofreading. All derivations were carried out and written up by the authors, who take full
responsibility for the claims. 

\appendix
\section{Rank averaging in a single draw} \label{app:selfavg}
In this appendix, we prove the self-averaging statement \eqref{eq:selfavg} that for almost every draw, the rank average of a fixed product of partition functions agrees with its Airy moment up to an error exponentially small in $u$.

\subsection{The Airy limit of one corner}\label{app:airy}
We first need the Airy limit of the partition functions themselves. Convergence of a fixed number of edge eigenvalues is not enough, because a partition function samples increasingly many levels as $u$ grows. 
We use the edge coordinate $x_{j,L}=L^{1/6}(\lambda_{j,L}-2\sqrt L)$, in which $Z_L(\beta)=\sum_je^{\beta(2/u_L)^{2/3}x_{j,L}}$.
At fixed rank $L$, all correlations of the eigenvalues are given by determinants of a single kernel.
In our normalization, let $\varphi_j=\frac{1}{(2\pi)^{1/4}\sqrt{j!}}\operatorname{He}_j(x)e^{-x^2/4}$ where $\operatorname{He}_j$ are the Hermite polynomials. The kernel is $K_L(X,Y)=\sum_{j=0}^{L-1}\varphi_j(X)\varphi_j(Y)$ and we take $\widehat K_L$ to be the kernel after changing to $X=2\sqrt{L}+L^{-1/6}x$. Standard uniform Hermite asymptotics give \cite{Johnstone_2012,Olver1974}
\begin{equation}\label{eq:Adensity}
 \widehat K_L(x,x)\le C
 \begin{cases}
 1+\sqrt{|x|},&x\le0,\\
 e^{-c x^{3/2}},&x>0.
 \end{cases}
\end{equation}
Inside the edge the Boltzmann factor suppresses the spectrum, while outside the edge the density itself is exponentially small. In particular,
\begin{equation}\label{eq:momentbound}
    \left\langle |Z_L(\beta)|^q\right\rangle_\GUE \le C_q(1+u_L^q(\Re \beta)^{-3q/2})\le C_qu_L^{A_q}
\end{equation}
for each fixed positive integer $q$. To see this for a product of traces, group factors that refer to the same eigenvalue. Each remaining joint density is a determinant $\det \widehat{K}_L(x_i,x_j)$, which Hadamard's inequality bounds by $\prod_i \widehat{K}_L(x_i,x_i)$.
The same argument works with finitely many factors of $|x|$, for temperature derivatives, and for the Airy model.
We can keep only the eigenvalues with 
\begin{equation}
    x\in J_u=[-Du^{5/3},Du^{2/3}\log u].
\end{equation}
Eigenvalues below $J_u$ are Boltzmann suppressed, and those above are exponentially rare, so by \eqref{eq:Adensity} they change any fixed moment of the partition functions by
at most $Cu^Ae^{-cDu}$, which is smaller than any power of $L$ for large $D$. 
On $J_u$, $\varphi_j$ near their turning point are Airy functions, and the kernel is then
\cite{Olver1974,Johnstone_2012}
\begin{equation}
    \sup_{x,y\in J_u}|\widehat K_L(x,y)-K_\Ai(x,y)|\le Cu^AL^{-2/3}.
\end{equation}
A fixed moment of the partition functions is a finite sum of integrals of determinants. Replacing their kernels one at a time on $J_u$, then restoring the negligible tails, proves the mean estimate \eqref{EFBL}, $\braket{F_{B,L}}_\GUE = m_B(u_L)+O(u_L^AL^{-2/3})$.
The same moment bounds applied after differentiating the thermal weights imply $|m'_B(u)|\le Cu^A$.

\subsection{Distant corners decorrelate}\label{app:decor}
The joint eigenvalue correlations of nested GUE corners are determinants of an explicit kernel \cite{Nordenstam:2006,Forrester:2011}, and we need its finite-rank form rather than only its extended-Airy limit.

Take the two ranks to be $L$ and $L-k$ with $k \leq L/2$, and write $X_n(x) = 2\sqrt{n}+n^{-1/6}x$.
After multiplying the kernel by factors that cancel in all correlation functions, the two off-diagonal blocks of the kernel can be written as
\begin{align}
\begin{aligned}
    &\widehat K_{L-k,L}(x,y)=(L(L-k))^{-1/12}\sum_{q=1}^{L-k}\frac{d_{-q}(L)}{d_{-q}(L-k)}\varphi_{L-k-q}(X_{L-k}(x))\varphi_{L-q}(X_{L}(y))\\
    &\widehat K_{L,L-k}(y,x)=-(L(L-k))^{-1/12}\sum_{p=0}^\infty\frac{d_{p}(L-k)}{d_{p}(L)}\varphi_{{L}+p}(X_{L}(y))\varphi_{L-k+p}(X_{L-k}(x))
\end{aligned}
\end{align}
where $d_\ell(n)=\left(\Gamma(n+\ell+1)/\Gamma(n+1)\right)^{1/2}$. These are Gaussian specializations of the finite-rank formulas in \cite{Forrester:2011}. Their rank dependence is controlled by the factorial inequalities
\begin{equation}
\begin{aligned}
\frac{d_{-q}(L)}{d_{-q}(L-k)}&=\prod_{a=0}^{q-1}\left(\frac{L-k-a}{L-a}\right)^{1/2}\le e^{-kq/(2L)},\\
\frac{d_{p}(L-k)}{d_{p}(L)}&=\prod_{b=L-k+1}^{L}\left(\frac{b}{b+p}\right)^{1/2}\le \left(\frac{L}{L+p}\right)^{k/2}.
\end{aligned}
\end{equation}
For $k\ge L^{2/3}$, the sum of either set of upper bounds is $O(L/k)$. Moreover, the global bound $||\varphi_j||_\infty\le C(j+1)^{-1/12}$ \cite{krasikov2004newboundshermitepolynomials} bounds each product of Hermite functions with $j$ of order $L$, including the prefactor $(L(L-k))^{-1/12}$, by $CL^{-1/3}$. In the first sum, terms with $q>(L-k)/2$ have smaller indices but carry the extra factor $e^{-ck}$, so their entire contribution is negligible. We therefore obtain, uniformly in $x,y$,
\begin{equation}\label{eq:K+K}
    |\widehat K_{L-k,L}(x,y)|+|\widehat K_{L,L-k}(y,x)|\le C\frac{L^{2/3}}k,\quad k\ge L^{2/3}.
\end{equation}
Now expand $F_{B,L-k}F_{B,L}$ using these determinants, grouping labels attached to the same eigenvalues as above. Subtracting $\langle F_{B,L-k}\rangle_\GUE\langle F_{B,L}\rangle_\GUE$ removes all determinant terms that stay within separate rank blocks. Every term left over crosses from one block to the other {and back}, so it contains at least 2 off-diagonal kernels. Restricting the thermal integrals to $J_u$, the other kernel factors, integration ranges, and thermal weights contribute only powers of $u$. Equation \eqref{eq:K+K} then gives $Cu^AL^{4/3}/k^2$ for $k\ge L^{2/3}$. The discarded tails are $O(L^{-Q})$ for arbitrary fixed $Q$, which can be absorbed in this bound for $k\le L/2$. For $k<L^{2/3}$, the moment bound \eqref{eq:momentbound} and Cauchy-Schwarz suffice, proving \eqref{eq:cov}. 
Summing over the 2 elementary ranges $k\lesssim L^{2/3}$ and $k\gtrsim L^{2/3}$ yields
\begin{equation}\label{eq:covbound}
    \sum_{k=0}^{L/2}|\langle F_{B,L}F_{B,L-k}\rangle_{\GUE,c}|\le Cu^AL^{2/3}
\end{equation}
the corresponding bound with ranks interchanged follows in the same way. Nothing here used equal temperatures, so the same bounds hold 
with $F_{B,L-k}$ replaced by its complex conjugate, as the variance below requires.

\subsection{Rank windows and Mellin poles}\label{app:window}
Section \ref{sec:singledraw} uses the window average $\bar F_{B,\eta}(u)=\sum_L c_L(u)F_{B,L}$ of \eqref{eq:Fbar}, 
whose weights come from a smooth profile of width  $w_\eta(u)=e^{-\eta u}$ with $0<\eta<\frac{1}{6}$. The weights are nonnegative and sum to one up to an exponentially small error, and only corners with $|u_L-u|\le w_\eta(u)$ contribute.

A rank interval has width $u_{L+1}-u_L=L^{-1}+O(L^{-2})$. Hence, the window contains approximately $ Lw_\eta$ intervals, each with weight at most $\tfrac{C}{Lw_\eta}$. Applying \eqref{eq:covbound} to the weighted double sum of connected correlators gives the variance bound \eqref{eq:var}, $\langle|\delta\bar{F}_{B,\eta}(u)|^2\rangle_\GUE\le Cu^Ae^{-(\frac{1}{3}-\eta)u}$.
The mean estimate \eqref{EFBL}, together with $|m'_B(u)|\le Cu^A$, gives
\eqref{eq:meanbar}, $|\langle\bar{F}_{B,\eta}(u)\rangle_\GUE-m_B(u)|\le Cu^A(L^{-2/3}+w_\eta(u))$.
Both quantities are exponentially small in $u$. We next show that this holds for {one fixed draw}, at all sufficiently large window centers, rather than only on average at each center. This needs two facts about the corners of a typical draw. Let
\begin{equation}
    N_L(E)=\#\{j:\ x_{j,L}\ge -E\}
\end{equation}
count the eigenvalues of $G_L$ within distance $E$ of the edge, in the edge coordinate $x_{j,L}$. Integrating \eqref{eq:Adensity} gives $\langle N_L(E)\rangle_\GUE\le C(1+E^{3/2})$. 
Because the correlations are determinants of a kernel, $N_L(E)$ is distributed as a sum of independent Bernoulli variables \cite{Hough_2006}, so $\P\{N_L(E)\ge k\}\le (e\langle N_L(E)\rangle_\GUE/k)^k$. Taking $k=e^2\langle N_L(E)\rangle_\GUE+Q\log L$ gives the first bound below, and the second is the uniform upper tail of the largest GUE eigenvalue \cite{ledoux2009smalldeviationsbetaensembles}
\begin{align}
    \P \{N_L(E)>C_Q(1+E^{3/2})+Q\log L\}&\le L^{-Q},\quad 0\le E\le L^{2/3},\\
    \P \{\max_j x_{j,L} >D(\log L)^{2/3}\}&\le CL^{-cD^{3/2}}.
\end{align}
For $Q$ and $D$ large, these are summable over integer $E$ and $L$, so a typical draw violates either bound at only a finite number of ranks.
Using $N_L(E)\le L$ for $ E\ge L^{2/3}$, such a draw obeys
\begin{equation}
    \max_j x_{j,L}\le Cu_L^{2/3},\quad N_L(E)\le C(1+E^{3/2}+u_L)
\end{equation}
for all sufficiently large $L$ and all $E\ge 0$. Summing the positive edge contributions directly and integrating the negative contributions against $N_L(E)$ yields, 
uniformly in the imaginary parts of the inverse temperatures
\begin{equation}\label{eq:ZdZbound}
    |Z_L(\beta)|+|\partial_\beta Z_L(\beta)|\le C u_L^A.
\end{equation}
Thus the partition functions of a typical draw and their temperature derivatives grow at most polynomially in $u$.

On each unit interval $m\le u<m+1$, take about $e^{\gamma m}$ window centers spaced by $e^{-\gamma m}$ with $\eta <\gamma<\frac{1}{3}-\eta$. 
By Chebyshev's inequality and \eqref{eq:var}, the probability that any center on the grid deviates from its mean by more than $e^{-\varepsilon m}$ is at most $Cm^Ae^{-(\frac{1}{3}-\eta-\gamma-2\varepsilon)m}$. Summing over $m$, a typical draw deviates at only finitely many grid points.
Shifting the center by $h$ changes each weight $c_L(u)$ by at most $C|h|(u_{L+1}-u_L)/w_\eta^2$. By \eqref{eq:ZdZbound}, the window average changes by at most $Cm^A|h|/w_\eta(u)$. For $|h|\le e^{-\gamma m}$ this is at most $C m^A e^{-(\gamma-\eta)m}$, which is exponentially small because $\gamma>\eta$. Together with the mean estimate \eqref{eq:meanbar}, this gives, for a typical draw and every sufficiently large $u$,
\begin{equation}\label{eq:Fbar=m}
    \bar F_{B,\eta}(u)=m_B(u)+O (e^{-cu}),\qquad c>0.
\end{equation}

The transform \eqref{eq:MFB(s)} converges for sufficiently negative $\Re s$, because $F_{B,L}$ grows at most polynomially. The transform of the window average, $M_{\bar F}(s)=\int \d u\ u^{s-1} \bar F_{B,\eta}(u)$, weights  each $F_{B,L}$ by $ u^{s-1}$ averaged over a window of width $w_\eta$ around $u_L$, instead of by $u_L^{s-1}$. The two weights differ by a relative amount $O\left((1+|s|)w_\eta(u_L)\right)$, which is smaller than every power of $1/u$, so $M_{\bar F}-M_{F_B}$ converges for every $s$ and is entire. By \eqref{eq:Fbar=m}, $M_{\bar F}-M_{m_B}$ is entire as well.  Therefore $M_{F_B}-M_{m_B}$ is entire, which is the condition of Section \ref{sec:topgrav}.

\bibliographystyle{JHEP}
\bibliography{main}
\end{document}